\documentclass[11pt,letterpaper]{article}
\usepackage[letterpaper,margin=1.06in,footskip=25pt]{geometry}
\usepackage{amsmath,amssymb}
\usepackage{xcolor,graphicx}
\definecolor{ink}{RGB}{17,56,92}
\usepackage[unicode,colorlinks=true,allcolors=ink,bookmarksnumbered=true]{hyperref}
\hypersetup{pdfauthor={Yuyang Gao},pdftitle={Sampling Directed Eulerian Tours in \~{O}(m) Time}}
\newtheorem{theorem}{Theorem}
\newtheorem{lemma}[theorem]{Lemma}
\newtheorem{proposition}[theorem]{Proposition}
\newtheorem{corollary}[theorem]{Corollary}
\newenvironment{proof}[1][Proof]{\par\smallskip\noindent\textit{#1.}\enspace\ignorespaces}{\unskip\nobreak\enspace\hfill\(\square\)\par\smallskip}
\newcommand{\E}{\mathbb E}

\newcommand{\Var}{\operatorname{Var}}
\newcommand{\Ent}{\operatorname{Ent}}
\newcommand{\KL}{\operatorname{KL}}
\newcommand{\TV}{\mathrm{TV}}
\newcommand{\calE}{\mathcal E}
\newcommand{\ind}{\mathbf{1}}
\newcommand{\eps}{\varepsilon}
\newcommand{\polylog}{\operatorname{polylog}}

\newcommand{\bit}{\{0,1\}}
\newcommand{\head}[1]{\par\smallskip\noindent\textbf{#1.}\enspace}
\allowdisplaybreaks[1]

\title{Sampling Directed Eulerian Tours in $\widetilde{O}(m)$ Time}
\author{Yuyang Gao\\[2pt]{\normalsize Peking University}}
\date{}

\begin{document}
\maketitle
\thispagestyle{empty}
\begin{abstract}
\noindent
We sample a nearly uniform directed Eulerian tour in $\widetilde{O}(m)$
worst-case time for inverse-polynomial total variation error, where
$m$ is the number of labeled arcs. This improves the
$\widetilde{O}(m^{3/2})$ bound of Anari (2026). For any error $\eps\in(0,1/2]$, the time is
$\widetilde{O}(m\log(1/\eps))$, hiding only logarithms in $m$.
We use $O(m\log^2(2m))$ words. The word count is independent of
precision. For binary input $q=\lceil\log_2(1/\eps)\rceil$, each
word has $O(\log(2m)+\log(2+q))$ bits. The same bounds hold for
rooted spanning arborescences in directed Eulerian multigraphs.

The starting point is Anari's flip-and-repair walk. A flip breaks
a tour into two cycles. The walk must choose uniformly among all
locations that rejoin them. We change the walk so that it moves
only when a maintained subset of locations contains exactly two
repairs, one of which undoes the flip. Finding the other one reduces
to deterministic dynamic connectivity. The subsets persist over
many steps, and the evolving tour can reveal information about
them. We bound this dependence by an entropy comparison that
charges the cost of retaining a pair to two kinds of refresh.
For larger degrees, we rewire switch networks around the current
tour. This preserves the uniform law in every ideal round and
keeps the network size independent of the requested accuracy.
\end{abstract}

\section{Introduction}

A directed Eulerian tour can be found in linear time. Generating one
uniformly is subtler. Pairing incoming and outgoing arcs independently
at each vertex gives a random collection of cycles, and conditioning on
one cycle can be costly. For example, arrange $k$ copies of the cyclic
word $a\,b\,a\,b$ on disjoint alphabets consecutively around a circle.
Draw one arc from each letter to the next. In each block only two of
the four local settings give a through path without an extra cycle.
A global tour therefore occurs with probability $2^{-k}$.

The input consists of two endpoint arrays for $m\ge1$ directed arcs.
The vertex labels lie in $\{0,\ldots,m-1\}$. The nonisolated vertices
are strongly connected and balanced. Array positions distinguish
loops and parallel copies.
We work on the nonisolated vertices. A tour lists every arc once in cyclic order with
matching endpoints. We identify rotations, equivalently fixing a
particular first arc. Let $\Omega$ denote this set of tours and $\mu$
its uniform law. We write $\log$ for the natural logarithm and
$\|\alpha-\beta\|_{\TV}=\frac12\sum_x|\alpha(x)-\beta(x)|$.

For inverse-polynomial error we reduce the worst-case time from
$\widetilde{O}(m^{3/2})$ \cite{Anari26} to $\widetilde{O}(m)$.
Here $\widetilde{O}$ suppresses only powers of $\log(2m)$.

\begin{theorem}[Near-linear tour sampling]\label{thm:main}
Given the zero-based arc list above and the integer in binary
$q=\lceil\log_2(1/\eps)\rceil$ for $0<\eps<1$, a randomized algorithm
returns a tour at total variation distance at most $2^{-q}\le\eps$
from $\mu$. On a word RAM with $\Theta(\log(2m)+\log(2+q))$ bits
per word and independent fair bits, it uses
\[
    O\!\left(m\log^7(2m)\log(2m/\eps)\right)
    \quad\text{worst-case time and}\quad
    O\!\left(m\log^2(2m)\right)\quad\text{words of space}.
\]
\end{theorem}

For inverse-polynomial error the bound is $O(m\log^8(2m))$.
Writing down the tour takes $\Omega(m)$ word operations.
Increasing $q$ can increase the word width. Thus our bit-space
upper bound is
$O(m\log^2(2m)(\log(2m)+\log(2+q)))$.
Each fair bit, memory access or elementary word operation costs one
step. Word operations include bitwise Boolean operations, shifts,
multiplication and integer division. We read $q$ in binary without
leading zeros, using $O(\log(2+q))$ bits.
Sections~\hyperlink{integers}{\ref*{sec:time}} and~\hyperlink{division}{\ref*{sec:work}}
show how to avoid division. The constants in the time bound are large.

\begin{corollary}[Rooted trees]\label{cor:trees}
For any specified nonisolated root, the same bounds hold for sampling
a nearly uniform spanning arborescence directed toward the root,
or directed away from it, on the nonisolated vertices.
\end{corollary}

\subsection{The cost of one repair}

Consider first a graph with two incoming and two outgoing arcs per
vertex. A tour specifies which exit follows each arrival. Swapping the
two exits at one vertex $i$ breaks the tour into two cycles. Every
vertex with one arrival in each cycle can rejoin them. We call these
vertices \emph{repairs}. They include the initiator $i$.

Anari \cite{Anari26} gives a sampler with
$O(m^{3/2}\polylog(m/\eps))$ worst-case time. His reference chain picks
a uniform initiator and then a uniform repair. On $n$ degree-two vertices
it mixes in a nearly linear number of steps. The extra square-root
factor comes from the cost of implementing a step in that algorithm.
Our starting observation is that reporting \emph{some} repair is much
easier than sampling a uniform one. After cutting the two tour edges
at $i$, any spanning tree connecting the two sides must cross between
them. A deterministic dynamic forest locates a crossing in polylogarithmic
time. After deleting that witness, we can look for a second one.

How can the walk use an arbitrary witness? Choosing the earliest repair
in a random ranking is uniform for a fixed query. Reuse the ranking,
however, and even a uniform starting tour can acquire bias in two steps.
Appendix~\ref{sec:obstructions} gives a four-vertex example whose bias
amplifies to almost maximal total variation. We instead thin the labels
until only two active repairs remain. Once the initiator is known, the
other repair is unique, so the order of reporting cannot bias the move.

\subsection{Why the subsets can persist}

We include a table of independent bits in the target distribution.
Each row keeps about half the labels surviving the preceding rows.
We choose a level, then a uniform surviving initiator. A move is allowed
only if the restricted repair set has size two. Reversing a move swaps
the two labels and exposes the same broken tour. This proves detailed
balance with the table held fixed. On its own this gives no useful
mixing bound. For example, when every label repairs every initiator,
a fixed nested table exposes at most one usable pair. Even refreshing
individual bits at preassigned addresses can require quadratically
many bit refreshes (Proposition~\ref{prop:refresh}). On that graph
Appendix~\ref{sec:sharp} determines the sharp costs for a restricted
table model. Preassigned updates cost order $n^2$, compared with
$n\log n$ for adaptive updates whose table remains fair at fixed times.

\begin{figure}[tbp]
\centering
\includegraphics[width=\linewidth]{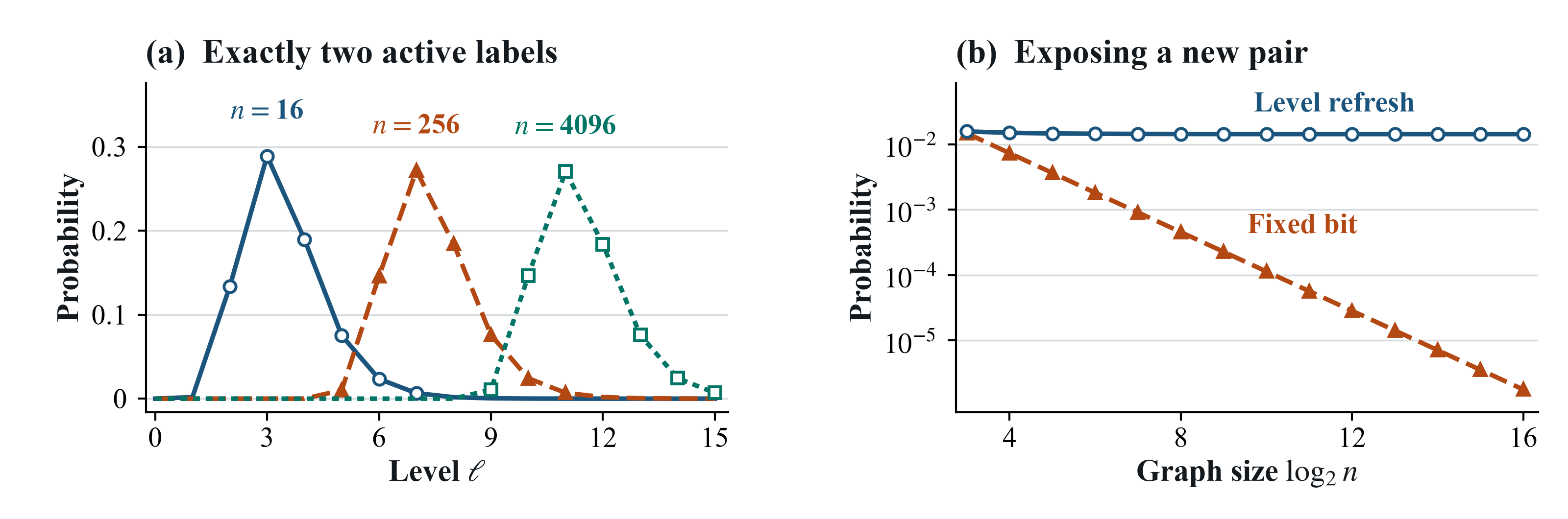}
\caption{\textbf{Finding a pair and exposing a new pair.}
(a) At level $\ell$ a fair table has
$\operatorname{Bin}(n,2^{-\ell})$ active labels.
(b) At level $\ell=\log_2 n-1$, compare one level refresh with redrawing
one preassigned bit of that row. The event is a jump from at most one
to exactly two labels at level $\ell+1$ while level $\ell$ has at
least three. These are binomial probabilities under the reference law.
Appendix~\ref{sec:probplot} gives the formulas.}
\label{fig:pairs}
\end{figure}

Figure~\ref{fig:pairs} illustrates the distinction on the all-repairs
example. At a suitable level a fresh fair table has exactly two active
labels with constant probability. Panel (b) compares two ways of
exposing a pair in one update of a fresh fair table. The event shown
has probability $O(1/n)$ for a preassigned bit and $\Omega(1)$ for
a level refresh. Both updates redraw at most one bit in expectation.

The proof compares the squared differences for a labeled pair before
and after one more row is exposed. If there are $N$ initiators and $d$
repairs, the pair has reference weight $1/(Nd)$. Retaining the two
labels costs a factor of four in probability. The new counts $N'$ and
$D$ are typically about half as large, making the new weight about
four times larger. The difficulty is to make this cancellation hold
over a logarithmic number of levels, for every density on tours and
tables.

Lemma~\ref{lem:pair} gives a change of measure for each pair. Its
weights vanish unless the repair count falls by a constant fraction.
They transfer the pair contribution pointwise with a bounded potential.
The remaining cost comes from replacing each endpoint's original row
law by this common law. A bit belonging to the pair matters much more
than a generic bit. We account separately for the pair, its repair set
and the entire active set. Summing these costs requires no bound on
the number of repair sets that contain a given label. It leads to two
updates that redraw part of one row, one on an active set and one on
a repair set. Both choose their positions using earlier rows.
A stopping rule lets the algorithm pay for listing a whole repair set
only rarely.

Theorem~\ref{thm:comparison} gives the entropy comparison for a general
class of finite walks with labeled repairs. Section~\ref{sec:graph}
applies the reference bound of Anari and implements the updates
by dynamic connectivity. Appendix~\ref{sec:direct} gives a direct
proof of the bound with a larger constant. Section~\ref{sec:time} accounts for random bits
and rare expensive steps. Section~\ref{sec:degree} handles arbitrary
degrees. Its wiring is chosen so the input tour has a known lift, and
a bijection makes uniformity invariant even on a poorly mixed network.
Appendix~\ref{sec:conditioning} shows why the distinction matters.
On a three-vertex graph, independently shuffling both ends of a
network can leave a bias even when the inner sampler is exact.
We determine the switch budget up to an additive constant for this
independent rule on a family of such graphs.
Appendix~\ref{sec:checks} describes the Lean proofs and the
remaining steps in the word RAM analysis.

\subsection{Related work and scope}

The BEST correspondence \cite{BEST51} relates directed tours and rooted
trees. Parallel sampling algorithms for arborescences \cite{AHSS}
and directed tours \cite{ACV} address parallel depth. We measure
sequential work. We build on the representation, log-Sobolev bound and
switch networks of \cite{Anari26}. We change the transition kernel and
its implementation, and use a different reduction in which a fresh
network carries the current state between rounds. We use Mironov's
collision identity \cite{Mironov} for the switch analysis. The
contribution here is the choice of wiring in \eqref{eq:reroute}
and its effect on stationarity and contraction.

Restricted-domain sampling also appears in domain sparsification
\cite[Section 3.2]{ADVY}. There a set is enlarged at random and one
resamples within that domain. Our subsets restrict the labels of
transitions, and are themselves part of the persistent state.
Dynamic cutset structures can find witnesses, but their guarantees
need to be matched to the sampling rule. For example, the search
guarantee in \cite[Section 2 and Lemma 2.1]{GKKT} assumes updates
are oblivious to the outcomes of randomized searches. A chosen repair affects the next graph.
Our witness algorithm uses deterministic forest updates
\cite{HDT01,Thorup00}. We need neither a uniform cutset query nor a
randomness assumption on the update sequence.

% The entropy comparison is stated without assuming a graphical representation.
\section{A walk that moves on pairs}\label{sec:lift}

\subsection{The comparison problem}

Let $\mu$ be uniform on a nonempty finite set $\Omega$, and let $n\ge 2$.
At a state $x$, each label $i\in[n]$ determines a set $R_i(x)\subseteq[n]$
of repairs containing $i$. A choice of $j\in R_i(x)$ gives a state
$y=T(x,i,j)$. We assume that
\begin{equation}\label{eq:axioms}
 T(x,i,i)=x,\qquad (x,i,j)\longmapsto(y,j,i)
 \text{ is an involution},\qquad R_i(x)=R_j(y).
\end{equation}
The involution acts on \emph{labeled} transitions. Different triples may
produce the same transition between states. Our sums retain them all.

The reference walk $P$ draws $i$ uniformly from $[n]$, then $j$ uniformly
from $R_i(x)$. The assumptions imply reversibility. For a probability law
$\rho$ and $f\ge0$, set
$\Ent_\rho f=\E_\rho[f\log f]-(\E_\rho f)\log(\E_\rho f)$, with
$0\log 0=0$. We use one analytic input, the classical log-Sobolev inequality
\begin{equation}\label{eq:base-lsi}
 \Ent_\mu(g^2)\le C_0\calE_P(g,g),\qquad
 \calE_P(g,g)=\tfrac12\E_{x\sim\mu,\,i,\,j}
        (g(x)-g(T(x,i,j)))^2
\end{equation}
for all real $g$, with $C_0\ge0$ and $i,j$ drawn as in $P$.

\subsection{Persistent random subsets}

Put $L=3\lceil\log_2(2n)\rceil$. Let $H_0,\ldots,H_{L-1}$ be rows of
$n$ bits. We identify each row with the set of its ones. Under the reference
law $\nu$ all bits are independent and fair. Form the nested sets
\[
 A_0=[n],\qquad A_{\ell+1}=A_\ell\cap H_\ell\quad(0\le\ell<L).
\]
The state is $(x,H)$ and the target law is $\pi=\mu\times\nu$.
At level $\ell$, abbreviate $A=A_\ell$, $N=|A|$ and, for $i\in A$,
$R=R_i(x)\cap A$, $d=|R|$. Refreshing a block replaces its bits with
independent fair bits. Each step of $Q$ chooses uniformly among the following
$J=3L+1$ kernels. An empty choice or a failed test leaves the state unchanged.

\begin{description}
\item[Move $M_\ell$ ($0\le\ell<L$).]
Hold with probability $1/2$. Otherwise choose $i$ uniformly from $A$.
If $d=2$, choose $j$ uniformly from $R$ and move to $T(x,i,j)$.
\item[Level refresh $U_\ell$ ($0\le\ell<L$).]
If $N>2$, refresh the bits of $H_\ell$ indexed by $A$ with probability $1/N$.
\item[Local refresh $B_\ell$ ($0\le\ell<L$).]
Choose $i$ uniformly from $A$. If $d>2$, refresh the bits of $H_\ell$
indexed by $R$ with probability $1/d$.
\item[Full refresh $U$.]
Refresh all rows with probability $1/n$.
\end{description}

A move and its reverse see the same active set and the same restricted
repair set by~\eqref{eq:axioms}. A refresh of row $\ell$ selects a block and
a refresh probability using only $x$, the earlier rows and fresh randomness.
Conditionally on those data the update preserves the fair product law and
is reversible. Thus every kernel is reversible for $\pi$.
The laws encountered at intermediate times may have arbitrary dependence
between the rows and $x$.

\begin{theorem}[Entropy contraction]\label{thm:comparison}
Under \eqref{eq:axioms} and \eqref{eq:base-lsi}, for every density $F$
with respect to $\pi$,
\begin{equation}\label{eq:contraction}
 \Ent_\pi F\ \le\ C(C_0L^2+nL)\big(\Ent_\pi F-\Ent_\pi(QF)\big)
\end{equation}
for an absolute constant $C$.
\end{theorem}

The comparison concerns the cost of reducing entropy on the enlarged
state space. In particular, the time to randomize auxiliary bits can
exceed the actual mixing time of $P$ on $\Omega$.

\subsection{Entropy loss and movement}\label{sec:energy}

For a stationary kernel $K$ on the enlarged space write
$D_K=\Ent_\pi F-\Ent_\pi(KF)$. Convexity gives
$\sum_K D_K\le J D_Q$, where the sum is over the displayed kernels.
We shall use the identities and bound
\begin{equation}\label{eq:row}
 D_K=\E_{s\sim\pi}\Ent_{K(s,\cdot)}F
 \ \ge\ \E_{s\sim\pi}\Var_{K(s,\cdot)}\sqrt F .
\end{equation}
Indeed, the equality follows from stationarity. Under any probability
law $\rho$, apply $u\log u-u+1\ge(\sqrt u-1)^2$ to $F/\E_\rho F$
and multiply by $\E_\rho F$. The resulting squared error about
$\sqrt{\E_\rho F}$ dominates the variance. A zero mean gives zero
on both sides. For $K=(I+K')/2$, retaining pairs with one draw
from each component of the mixture in the variance yields
\begin{equation}\label{eq:lazy}
 D_K\ \ge\ \tfrac14\E_{s\sim\pi,\,s'\sim K'(s,\cdot)}
              \big(\sqrt{F(s)}-\sqrt{F(s')}\big)^2 .
\end{equation}

Let $Z_\ell=(H_0,\ldots,H_{\ell-1})$ and define
$g_\ell(x,Z_\ell)=(\E_\nu[F(x,H)\mid Z_\ell])^{1/2}$.
Suppress the prefix in the notation for $g_\ell$. Put
\[
 b_\ell=n(3/4)^\ell,\qquad
 \Phi(s)=\left(\frac{s}{s-1}\right)^7\quad(s>1).
\]
On $[2,\infty)$ we have $1\le\Phi\le128\le256$.
We track the contribution of each ordered pair until its active repair
set has size two. Define the intermediate energies
\begin{equation}\label{eq:energy}
 E_\ell=\frac12\E_{\mu,\nu}\!
 \left[\frac{1}{N}
  \sum_{\substack{i\in A\\2\le d\le b_\ell}}\frac{\Phi(d)}{d}
  \sum_{j\in R\setminus\{i\}}
        (g_\ell(x)-g_\ell(y))^2\right],\qquad y=T(x,i,j).
\end{equation}
All expressions on empty sets are zero. The identity $T(x,i,i)=x$
and $\Phi\ge1$ give $E_0\ge\calE_P(g_0,g_0)$.
Also $b_L<2$, so $E_L=0$.

For $d=2$ the kernel $M_\ell$ already performs the required move.
The contribution of these pairs to $E_\ell$ is at most $2\Phi(2)D_{M_\ell}$.
To see this, use \eqref{eq:lazy} and take the $L^2$ norm over unused
rows on both ends of the move. The move uses only the prefix, so the
reverse triangle inequality bounds the squared difference of the two
norms by the mean squared difference in \eqref{eq:lazy}.
The rest of the proof treats $d\ge3$.

\section{Following a labeled pair through the levels}\label{sec:transfer}

Fix $0\le\ell<L$, $x,Z_\ell$ and any $i\in A$, $j\in R\setminus\{i\}$ with $d\ge3$.
For the transfer in \eqref{eq:energy} we further restrict to $d\le b_\ell$.
Write $W=H_\ell$, $N'=|A\cap W|$ and $D=|R\cap W|$.
We shall compare the two ends $x,y$ using a common probability measure on
the next row. This is possible because the whole repair set, including its
labels, is the same at the two ends. In this section all unqualified
expectations over $W$ use its fair product law, denoted by $\lambda$.

\subsection{A change of measure with bounded influence}

Retaining two specified labels costs a factor of four. The new denominators
$N'D$ are typically about a quarter of $Nd$. We need a comparison that
also holds for atypical sizes. For a function $w$ of the row, let
$\operatorname{osc}_k(w)$ be its largest change when only bit $k$ is altered.

\begin{lemma}[Pair comparison]\label{lem:pair}
There is a nonnegative function $w=w(W)$ with $\E w=1$ that depends only
on the bits of $A$. On its positive support, $i,j\in W$, $2\le D<3d/4$ and
\begin{equation}\label{eq:pointwise}
 \frac{\Phi(d)}{Nd}\,w(W)\ \le\ \frac{\Phi(D)}{N'D}.
\end{equation}
For an absolute constant $b$, the oscillations for $k\in A$ satisfy
\begin{equation}\label{eq:osc}
 \operatorname{osc}_k(w)\le b/r_k,\qquad
 r_k=\begin{cases}
 1& k=i,j,\\
 d& k\in R\setminus\{i,j\},\\
 N& k\in A\setminus R.
 \end{cases}
\end{equation}
\end{lemma}

\begin{proof}
Let $C=\{i,j\in W\}$. Define
\[
 X=2N'/N,\qquad Y=2D/d,\qquad
 h(t)=[1-4(t-1)^2]_+,\qquad v=(2-X)(2-Y)h(Y).
\]
Write $a=\E[v\mid C]$. We choose $w=4\ind_C v/a$.
The event $C$ has probability $1/4$. We shall prove $a>0$, so
$\E w=1$. Positivity of $w$ requires $2\le D$ and $d/4<D<3d/4$.
The main point is to preserve enough mass when the row is thinned.

Put $T=2D-d$ and write $S_k$ for the sum of $k$ independent fair
signs, with $S_0=0$. Given $C$, $T$ has law $2+S_{d-2}$.
Averaging over the bits of $A\setminus R$ replaces $2-X$ by
$1-T/N$, while $2-Y=1-T/d$.

We use the identity
$\E[(k-S_k)f(S_k)]=k\E f(S_{k-1}-1)$ for $k\ge1$.
Indeed $k-S_k$ counts minus signs twice, and each specified sign is
negative with probability $1/2$. Apply the identity first to $d-T$
and then to the remaining factor $N-1-S_{d-3}$, splitting it as
$(N-d+2)+(d-3-S_{d-3})$. For every function $f$ this gives
\begin{align}
 &\E[(2-X)(2-Y)f(T)\mid C] \notag\\
 &\quad=\frac{d-2}{Nd}\left(
     (N-d+2)\E f(1+S_{d-3})+(d-3)\E f(S_{d-4})\right).
 \label{eq:peel}
\end{align}
The last term is omitted when $d=3$.

The second moments of the two arguments on the right are $d-2$ and
$d-4$, respectively. Keeping them separate and using
$h(Y)\ge 1-4T^2/d^2$ gives
\begin{equation}\label{eq:mass}
 a\ge a_0=\frac{d-2}{Nd}
 \left[(N-d+2)\left(1-\frac{4(d-2)}{d^2}\right)
       +(d-3)\left(1-\frac{4(d-4)}{d^2}\right)\right].
\end{equation}
Both parenthesized moment bounds are at least $1/2$, so
$a\ge(1-2/d)(1-1/N)/2\ge1/9$. For $d\ge4$ we also have
\begin{equation}\label{eq:normalization}
 a\ge(d/(d+1))^7.
\end{equation}
Indeed, set $z=d-4$. Expanding the first three binomial terms gives
\begin{align*}
 Nd^5\big[a_0(1+7/d+21/d^2)-1\big]
 &= (N-d)(16+6z^2+11z^3+z^4)\\
 &\quad +64+536z+274z^2+23z^3+2z^4\ge0 .
\end{align*}

Since $vXY\le h(Y)$ and $XY=4N'D/(Nd)$, it suffices to show
$\Phi(d)h(Y)\le a\Phi(D)$ on the support. If $d=3$, then $D=2$
and $h(Y)=5/9\le(4/3)^7/9$. If $d\ge4$, by \eqref{eq:normalization}
it suffices that
\[
 h(Y)\le \left(\frac{(d-1)(d+T)}{(d+1)(d+T-2)}\right)^7
 =\left(1-\frac{2(T-1)}{B}\right)^7,\qquad B=(d+1)(d+T-2).
\]
The base is positive and is at least one if $T\le1$. For $T>1$,
$B\ge d^2-1\ge 7d^2/8$ and $4(T-1)\le T^2$. Bernoulli's inequality
bounds the seventh power below by $1-14(T-1)/B\ge1-4T^2/d^2$,
as required.

Finally $0\le w\le144$, which handles $i,j$. For the remaining
bits hold $C$ fixed. Changing a bit of $A\setminus R$ changes only $X$
and costs at most $144/N$ in $w$. For a bit of $R\setminus\{i,j\}$,
$h$ is $4$-Lipschitz. Changing the three factors of $v$ successively
costs at most $(4+4+32)/d$. Thus the oscillation is at most $1440/d$.
We use $b=2^{11}$, which also permits the argument in
Appendix~\ref{sec:checks}.
\end{proof}

\head{Why exponent seven}
For this particular $w$, seven is the smallest integer exponent giving
\eqref{eq:pointwise} for every row. At $N=d=20$, conditional on $C$
we have $N'=D=2+\operatorname{Bin}(18,1/2)$. Direct summation gives
$a=58850991/81920000<(18/19)^6$. At $N'=D=10$ the comparison with
exponent $s$ requires $a\ge(18/19)^s$. Thus $s\le6$ fails for
this choice of weight in the pointwise comparison.

The walk never evaluates this weight. We use it to compare the two endpoints.
Let $g_w(x)=(\E_W[w\,g_{\ell+1}(x)^2])^{1/2}$ and use the same $w$ at $y$.
The reverse triangle inequality in $L^2(w\lambda)$ and
\eqref{eq:pointwise} yield
\begin{equation}\label{eq:transport}
 \frac{\Phi(d)}{Nd}(g_w(x)-g_w(y))^2
 \le \E_W\!\left[
   \ind_{\{w>0\}}\frac{\Phi(D)}{N'D}
        (g_{\ell+1}(x)-g_{\ell+1}(y))^2\right].
\end{equation}
The integrand is zero off the support. For $d\le b_\ell$ on the support,
$D\le b_{\ell+1}$. For a fixed extended prefix the same ordered triple
has just one parent prefix. Consequently the right sides sum, with the
outer measure and factor $1/2$ in \eqref{eq:energy}, to at most $E_{\ell+1}$.
It remains to bound the discrepancy between $g_\ell$ and $g_w$ at both
ends.

\subsection{The cost of conditioning both ends}\label{sec:info}

The change of measure can favor configurations that have very little
mass at an endpoint under $F$. We control this effect by measuring how
much information the next row carries. Keep $x,Z_\ell$ fixed and write
\[
 f(W)=g_{\ell+1}(x)^2,\qquad m_f=\E_\lambda f=g_\ell(x)^2,\qquad
 I_S=\Ent_{\lambda_S}\!\big(\E_\lambda[f\mid W_S]\big)
 \quad (S\subseteq A).
\]
Write $I_i$ and $I_{ij}$ for singleton and pair sets of coordinates.
For this fixed endpoint all the $I_S$ come from the same $f$, even as
the initiator and repair vary.

\begin{lemma}[Endpoint cost]\label{lem:endpoint}
For the weight in Lemma~\ref{lem:pair},
\begin{equation}\label{eq:endpoint}
 (g_\ell(x)-g_w(x))^2
   \le 2b^2\left(I_{ij}+\frac{I_R}{d}+\frac{I_A}{N}\right).
\end{equation}
\end{lemma}
\begin{proof}
If $m_f=0$ both norms are zero. Otherwise set $\tau=f\lambda/m_f$.
Then $I_S=m_f\KL(\tau_S\Vert\lambda_S)$ and
\[
 (g_\ell(x)-g_w(x))^2
   = m_f(1-\sqrt{\E_\tau w})^2
   \le m_f(\E_\tau w-\E_\lambda w)^2 .
\]
Order the bits in $A$ in three groups, first $i,j$, then
$R\setminus\{i,j\}$, then $A\setminus R$. Replace the reference law
one conditional bit at a time. In each intermediate law a prefix is drawn
from $\tau$ and all later bits are independent and fair. If $p_k$ is
the conditional probability of a one under $\tau$ given the previous bits,
the change in the mean of $w$ at step $k$ has magnitude at most
$c_k\E_\tau|p_k-1/2|$, where $c_k=\operatorname{osc}_k(w)$.
Consequently
\begin{align*}
 (\E_\tau w-\E_\lambda w)^2
 &\le \left(\sum_{k\in A} r_kc_k^2\right)
       \left(\sum_{k\in A}\frac{\E_\tau (p_k-1/2)^2}{r_k}\right)\\
 &\le\frac{2b^2}{m_f}\left(
 I_{ij}+\frac{I_R-I_{ij}}{d}+\frac{I_A-I_R}{N}\right).
\end{align*}
The first factor is at most $4b^2$ by \eqref{eq:osc}. For the second,
use $2(p-1/2)^2\le\KL(\operatorname{Ber}(p)\Vert\operatorname{Ber}(1/2))$
and the chain rule for relative entropy in the indicated order.
Dropping the subtracted terms gives \eqref{eq:endpoint}.
\end{proof}

\subsection{Charging a row only once}\label{sec:charge}

An individual bit can appear in many repair sets. The following estimate
bounds its total charge without a bound on this multiplicity.
For independent reference bits the chain rule and convexity of
relative entropy give
\begin{equation}\label{eq:superadd}
 \sum_{i\in A} I_i\le I_A,\qquad
 \sum_{j\in R\setminus\{i\}}(I_{ij}-I_i)\le I_R-I_i.
\end{equation}
For the first inequality, conditioning a bit on its predecessors
increases its expected divergence from the fair law. For the second,
start with bit $i$ and use the same argument conditionally on that bit.
These statements concern a product \emph{reference} law and hold for
arbitrary $\tau$.

Write $R^{(i)}=R_i(x)\cap A$ and $d_i=|R^{(i)}|$. For fixed $i$,
\[
 \frac1{d_i}\sum_{j\in R^{(i)}\setminus\{i\}}I_{ij}
 \le I_i+\frac{I_{R^{(i)}}}{d_i}.
\]
Apply this inequality to \eqref{eq:endpoint}, average over initiators,
and use the first inequality of \eqref{eq:superadd}. The result is
\begin{align}
 &\frac1N\sum_{i\in A:\,d_i>2}\frac1{d_i}
 \sum_{j\in R^{(i)}\setminus\{i\}} (g_\ell(x)-g_w(x))^2 \notag\\
 &\hspace{1cm}\le 4b^2\left(
   \ind_{\{N>2\}}\frac{I_A}{N}
    +\frac1N\sum_{i\in A:\,d_i>2}\frac{I_{R^{(i)}}}{d_i}
                 \right).\label{eq:charge}
\end{align}
Here $w$ on the left is the weight for the particular pair in the sum.
The indicator accounts for levels at which neither type of refresh is active.

We verify that the expectation of the parenthesis in \eqref{eq:charge}
is at most $D_{U_\ell}+D_{B_\ell}$. Given $x,Z_\ell$, consider the
heat bath on the bits $W_S$ with all other bits held fixed. Write $V$
for all bits outside $W_S$ that have not been fixed by the prefix.
Using independence under the reference measure, its average row entropy
satisfies
\[
 \E_V\Ent_{\lambda_S}\big(F(x,Z_\ell,W_S,V)\big)
 \ \ge\ \Ent_{\lambda_S}\big(\E_V F(x,Z_\ell,W_S,V)\big)=I_S .
\]
This is convexity in the nonnegative function. For a mixture of heat
baths the row entropy of $F$ is concave in the row law, so we can
average the lower bounds with their selection probabilities. These
probabilities depend only on $x,Z_\ell$. Using \eqref{eq:row} now
gives precisely the two terms in parentheses.

The other endpoint $y$ contributes the same total. Indeed, the involution
\eqref{eq:axioms} preserves $N,d,R$ and the unordered pair $\{i,j\}$.
It also preserves $w$ and the uniform outer measure. This is where it
matters that the reverse transition sees the same set of repair labels.

\subsection{What else can be refreshed?}\label{sec:coverage}

The row argument permits a family of different kernels. For fixed
$x,Z_\ell$, let $S$ be a random subset of the row chosen independently
of the current and later bits. It may be empty. Suppose each bit in
$A$ belongs to $S$ with probability at least $c$. Then refreshing $S$
pays at least $c I_A$ in mean row entropy. To see this, extend the
definition of $I$ to the entire row $[n]$. Given a particular
$S$, first average out all later rows by convexity. The chain rule
then gives a lower bound $I_{[n]}-I_{[n]\setminus S}$.
Expose the bits in a fixed order. Each bit of $A\cap S$ in this
difference pays at least its increment in $I_A$ in that order,
since conditioning on extra reference coordinates increases the
expected divergence. Other increments are nonnegative. Averaging over
$S$ and using concavity in the row law proves the assertion.

Consequently, when $N>2$, redrawing one uniformly chosen active bit
every time $U_\ell$ is selected gives the same lower bound as redrawing
all $N$ with probability $1/N$. Their transition laws differ. With
three active zeros, for example, a simultaneous change to three ones
has probabilities zero and $1/24$, respectively. The same inequality
applies to $B_\ell$ conditional on its initiator, with $A$ replaced by
$R$. Efficiently finding one uniform repair can itself be expensive,
so our algorithm retains the block update.

\subsection{Closing the comparison}

\begin{proof}[Proof of Theorem~\ref{thm:comparison}]
Write $g_\ell(x)-g_\ell(y)$ as $g_w(x)-g_w(y)$ plus the two endpoint
errors. Use $(p+q)^2\le(1+1/L)p^2+(1+L)q^2$ for the first term and
the combined error. The contribution from $d=2$, \eqref{eq:transport}
and \eqref{eq:charge}, together with $1\le\Phi\le256$, yield
\begin{equation}\label{eq:recurrence}
 E_\ell\le (1+1/L) E_{\ell+1}+512D_{M_\ell}
       +2^{12} b^2L (D_{U_\ell}+D_{B_\ell})\quad(0\le\ell<L).
\end{equation}
In the error term each endpoint in \eqref{eq:charge} costs at most
$4b^2$ times the refresh loss before multiplying by $\Phi$.
The factor two from squaring their sum cancels the $1/2$ in
\eqref{eq:energy}. This gives the displayed coefficient since $1+L\le2L$.

Now $E_L=0$ and $(1+1/L)^L\le e<3$. The entropy chain rule, the full
refresh and \eqref{eq:base-lsi} imply
\begin{align*}
 \Ent_\pi F
 &=\Ent_\mu(g_0^2)+\E_\mu\Ent_\nu F(x,\cdot)\\
 &\le C_0 E_0+n D_U\\
 &\le \big(3\cdot2^{12}b^2 C_0 L+n\big)J D_Q .
\end{align*}
This proves \eqref{eq:contraction}.
\end{proof}

Since $Q$ is reversible, it evolves densities by $F\mapsto QF$.
Start with a fixed $x$ and independent reference bits. The initial
relative entropy is $\log|\Omega|$. For a density $f$,
$\E_\pi(\sqrt f-1)^2\le\Ent_\pi f$ as in \eqref{eq:row}, and
$\E_\pi(\sqrt f+1)^2\le4$. Factor $f-1$ and apply Cauchy--Schwarz.
Iteration of the entropy bound then gives, for
$A_*=(3\cdot2^{12}b^2 C_0 L+n)J$,
\begin{equation}\label{eq:mix}
 \|\mathcal L(x_t,H^{(t)})-\pi\|_{\TV}
       \le \sqrt{\log|\Omega|}\,\exp(-t/(2A_*)).
\end{equation}
Here $H^{(t)}$ denotes the full table after $t$ steps.
Projecting to $x_t$ can only decrease total variation.

\section{Implementing a step on a degree-two graph}\label{sec:graph}

Let $G$ be a strongly connected directed multigraph with $n$ vertices
of indegree and outdegree two. Arcs are distinct even when they have the
same endpoints. We first explain the link to the reference walk and then
give a deterministic reporting procedure for arbitrary successive queries.

\subsection{From tours to labeled repairs}

A local transition pairs the two incoming arcs of a vertex bijectively
with its two outgoing arcs. A list of local transitions gives a permutation
of the arcs, sending each arc to its successor. The list is a tour exactly
when this permutation consists of one cycle. Fix a reference tour, obtainable
by following unused arcs and splicing cycles in linear time. Relative to
this tour a state is a bit string recording which local bijections have
been switched. Write $x\triangle i$ for toggling bit $i$. In particular,
the number of tours up to cyclic rotation is at most $2^n$.

Toggling $i$ exchanges the successors of the two arrivals at $i$, cutting
the cycle into two. A second toggle at $j$ joins the cycles exactly when
the two arrivals at $j$ lie in different cycles. Let $R_i(x)$ consist of
all such $j$, including $i$. For $y=x\triangle i\triangle j$, the identity
$x\triangle i=y\triangle j$ gives the same intermediate permutation in
both directions. This proves \eqref{eq:axioms}.

Anari \cite[Theorems 6 and 8]{Anari26} identifies the feasible strings
with the nonzero principal minors of a real skew-symmetric matrix,
all of whose principal minors are zero or one. The reverse move from
an intermediate string is uniform on its feasible neighbors. For the
normalization in \eqref{eq:base-lsi}, his bound is $n(\log n+2)$.
To use one step count throughout, we take the weaker constant
\begin{equation}\label{eq:Anari}
 C_0=16n(\log n+2),\qquad n\ge2.
\end{equation}
Appendix~\ref{sec:direct} derives this directly from the successor
permutation. Its proof, also checked in Lean, uses signed flips and
a bound on squared tails. It applies under any initial choice of local
bijections. The sampler needs only the crossing test above.
If $n=1$, the two labeled loops have a unique cyclic tour.

\subsection{Finding a crossing edge in an arbitrary spanning tree}

Each arrival is identified with its incoming arc. Denote the two arrivals
at vertex $j$ by $a_j,b_j$ in a fixed order. For every level maintain a
simple undirected auxiliary graph on the $2n$ arrivals and $n$ private
vertices $p_j$. It has two types of edges.
\begin{itemize}
\item[$\bullet$] The tour edges connect consecutive arrivals around the current
cycle. Include also the permanent edges $a_jp_j$. We call all these
edges light.
\item[$\bullet$] For each $j\in A_\ell$, add one edge $p_jb_j$ labeled $j$, called
a chord.
\end{itemize}
The private vertices avoid parallel edges when the two arrivals are
consecutive. Since $2n\ge4$, the tour edges form a simple cycle.
The two edge types carry no numerical priorities.

For a query at $i$ delete the two tour edges from $a_i,b_i$ to their
respective successors. The light edges now have two components. On the
original arrivals these are the cyclic intervals $(a_i,b_i]$ and
$(b_i,a_i]$, exactly the vertex sets of the two cycles after toggling
$i$. A private vertex stays with its first arrival. A chord crosses
between the components if and only if its label is in $R_i(x)\cap A_\ell$.
This characterization includes the case of adjacent arrivals.

\begin{lemma}[Truncated reporting]\label{lem:report}
Set $H_*=\lceil\log_2(2n)\rceil$. After opening a query, one can report
successive distinct repairs in an unspecified order until exhaustion or a requested
stop. Opening, closing and reporting $k$ labels in total take
$O((1+k)H_*^2)$ amortized time at the queried level. The bounds hold
over the entire adaptive sequence of queries and updates.
\end{lemma}

\begin{proof}
Use Thorup's deterministic linear-space implementation
\cite[Sections 2 and 4, Proposition 2]{Thorup00} of the connectivity
algorithm of Holm, de Lichtenberg and Thorup \cite{HDT01}.
It maintains a spanning forest $F_0$ in $O(H_*^2)$ amortized
time per update. Record a link exactly when an inserted edge joins
two components. For a tree-edge deletion record the cut and, if
the replacement search succeeds, the link of the accepted edge.
The routine already knows the endpoints at each of these decisions.
Promoting an edge changes its level and preserves its status in
$F_0$. Hence the extra output consists of at most two endpoint
pairs per update, even when many internal levels change.

For each tree of $F_0$ keep a cyclic Euler walk with both orientations of
every tree edge and one marker $v\to v$ for each vertex. A balanced
sequence tree supports ranks and selection by rank in $O(H_*)$ time.
A link rotates two walks to their endpoint markers and concatenates
them with the two directed edge records. A cut splits at the two edge
records and removes them. These operations use a constant number of
sequence splits and joins. An isolated vertex retains its marker.

Keep a separate balanced sequence for the \emph{uncut directed tour},
shared by all levels. We can determine which light component contains
any arrival by comparing cyclic ranks with $a_i,b_i$ in $O(H_*)$ time.
Use the rank of $a_j$ to color $p_j$.

If $a_i,b_i$ are disconnected in the full auxiliary graph there is no
crossing chord. Otherwise consider the nonwrapping interval between
their markers in the linearized walk of their common tree. Color each
record by the light component of its tail. The interval has opposite
colors at its ends. Inspect the middle record and keep a half whose
ends still have opposite colors. After $O(H_*)$ iterations we have two
consecutive records of opposite colors. The head of the first is the
tail of the second, so the first record traverses a crossing chord.
The color sequence may change arbitrarily often. The search costs
$O(H_*^2)$ time.

Delete the reported chord temporarily and repeat. At the end restore
all deleted chords and both tour edges. Restoration uses ordinary
insertions, preserving the amortization over the full update sequence.
The maintained spanning forest after a query may differ from the forest
before it. The reporting order does not affect the transition probabilities of
the uncapped walk, as we show next.
\end{proof}

\begin{lemma}[Accounting from an empty graph]\label{lem:prefix}
At one level, consider any prefix of the algorithm's graph operations
starting from the empty graph. The $u$ updates and $v$ searches in
this prefix take $O(n+(u+v)H_*^2)$ time and $O(n)$ words. The same
bound applies when the prefix ends with a query still open. The
level can be reset in $O(n)$ time.
\end{lemma}
\begin{proof}
Give each insertion credit for the $O(H_*)$ level increases of
that edge before its deletion. In the implementation of
\cite[Sections 2 and 4]{Thorup00}, a level increase costs $O(H_*)$.
The remaining work per update visits $O(H_*)$ levels at $O(H_*)$
cost per level. Each search in the auxiliary Euler walk costs
$O(H_*^2)$, and its deletions and insertions count as updates.
The unused credit is nonnegative at every prefix and starts at zero.
Deletion can discard unused credit. No future insertion pays for
an earlier search.

Each auxiliary graph has maximum degree at most three. Each arrival
has at most two tour edges and one edge to a private vertex, and
each private vertex has degree at most two. Suppressing unary nodes
leaves a linear number of structural nodes. A node with $d$ children
needs $O(d)$ local tree records, so their total is linear as well.
Each bitmap fits in one word.
For Thorup's local trees, tabulate the integer base-two logarithms of
all sizes from one to $3n$ in a linear pass. Start with zero at one.
For each larger size, shift it right by one and add one to the table
entry at that index.

During a deletion the two size searches can reuse $O(n)$ words for
traversal stacks and lists of edges to promote. A stack frame needs
only a constant number of pointers, since a traversal can resume
via parent pointers. Use fixed pools and free lists for the edge,
tree and walk records. A linear pass initializes the free lists,
isolated vertices, singleton markers and empty directories. Resetting
discards the old level and its remaining credit together.
\end{proof}

\subsection{Maintaining the levels and sampling online}\label{sec:online}

Store the entire bit table, including inactive positions. Each $A_\ell$
has an array, an inverse position map and a size counter. Drawing a
uniform label reduces to drawing a bounded integer. For a change to
one label's bits, a pass through its column updates its memberships and
the corresponding chords. This uses $O(L)$ graph or array operations.
For a full refresh generate the whole table and rebuild all memberships
in one pass per column. Building all graphs from empty takes $O(nL)$
edge insertions and $O(nL H_*^2)$ time.

A successful move changes at most four successors. Cut the common
directed sequence after these arrivals and concatenate the resulting
paths in their new order. In each auxiliary graph delete the old
affected edges before inserting their replacements. The surviving tour edges
and the new ones together form the final cycle. A loop or two
oppositely directed copies of an edge would give a cycle of length
one or two in that single cycle of length $2n\ge4$. Distinct tails
also preclude identical directed copies. Hence every intermediate
edge set is simple, even if a new edge reverses a deleted one.
Edges incident to private vertices are unaffected.

For a move report at most three chords, restoring the graph before a
possible change of tour. For a local refresh at a fixed initiator we
must refresh all $d$ labels with probability $1/d$ when $d>2$.
Use the following procedure with fresh, independent coins.
\begin{quote}
Open the query and list its labels one at a time. On finding the
$k$th label, $k\ge2$, draw a uniform integer in $[k]$. If it equals
one, close the query and do nothing. If the list is exhausted without
failure, close the query and refresh the listed bits if there are
at least three labels.
\end{quote}
The last label participates in the test. Conditional on the state,
the initiator and the entire past, $d$ is fixed. Survival has probability
$\prod_{k=2}^d (1-1/k)=1/d$, irrespective of the order of reported
labels. In particular the procedure implements $B_\ell$ even if the
data structure has retained information about earlier queries.
Let $K_t$ be the number of labels reported at this step. For a local
refresh with $d>0$,
\begin{equation}\label{eq:budget}
 \E[K_t\mid d,\text{past}]=1+\sum_{k=1}^{d-1}\frac1k,\qquad
 \E[\text{number of labels refreshed}\mid d,\text{past}]\le1 .
\end{equation}
The first expectation charges temporary operations at one level.
Only an actual change of a label calls for a pass through all levels.

\section{Worst-case time for a degree-two graph}\label{sec:time}

We count operations on the dynamic structures before applying their
amortized bounds. A single step can be expensive. The algorithm uses
two global cutoffs, one for the number of operations and one for random
integer generation. A cutoff returns the initial legal tour.

\begin{theorem}[Degree two]\label{thm:two}
On a strongly connected degree-two graph with $n$ vertices and
binary precision $q\ge1$, total variation error at most $2^{-q}$
is achievable in worst-case time $O(nH_*^6(H_*+q))$ using $O(nH_*)$
words of $\Theta(H_*+\log(2+q))$ bits on the same RAM, where
$H_*=\lceil\log_2(2n)\rceil$.
\end{theorem}

\begin{proof}
For $n=1$, the two labeled loops have a unique cyclic order,
which we return directly. Henceforth let $n\ge2$.
Put $a=q+2$. To make the step count explicit, take
\[
 \widehat A=Jn(96\cdot2^{12}b^2 H_*L+1),\qquad
 T_*=2\widehat A(H_*+a),\qquad b=2^{11}.
\]
By \eqref{eq:Anari}, $C_0\le32nH_*$, so $\widehat A\ge A_*$ in
\eqref{eq:mix}. Since $\log|\Omega|\le n\log 2$, the error after $T_*$
steps of the ideal walk is at most $\sqrt n \exp(-H_*-a)\le2^{-a}$.
The step count is $O(nH_*^3(H_*+q))$.

\head{Counting requests}
We use one counter both to limit random choices and to pay for changes
to the data structures. A request of size $r$ returns a uniform
element of $[r]$. Size two gives a fair bit. Size one is a deterministic
charge. Begin with $nL$ bit requests for the table. At each step
use the following convention.
\begin{itemize}
\item[$\bullet$] Make $L-5$ deterministic charges and one request of size $J$
to select a kernel. Apart from reports and new bits, at most four
more requests are needed. For example, a move uses a holding bit,
the initiator, a bit choosing between staying and moving when $d=2$,
and in the latter case a size-one request for the unique other label.
An empty choice costs nothing.
\item[$\bullet$] On a local refresh, count the first report as a deterministic
charge and use the test of size $k$ as the charge for report $k\ge2$.
The procedure in Section~\ref{sec:online} requires no advance knowledge
of $d$. The at most three reports on a move are covered by entry.
\item[$\bullet$] Before redrawing $s$ bits in a single row, make $(L-1)s$
deterministic charges and then $s$ bit requests. A full redraw
uses just $nL$ bit requests. In either case update the memberships
after the bits have been generated.
\end{itemize}
The choice of which bit to refresh first can depend on the past.
Every ordering of the block gives independent fresh bits. The same
holds for indexing a uniform choice by any current array order.

Let $C_t$ count requests at step $t$, $R_t$ the columns refreshed
(counting each column once on a full redraw), and $K_t$ the reports on
a local refresh, zero otherwise. For any history $\mathcal F_{t-1}$,
\[
 C_t\le L(1+R_t)+K_t\le M:=2nL,\qquad
 \E[C_t\mid\mathcal F_{t-1}]\le3L .
\]
Indeed, each kernel refreshes at most one column in expectation,
and \eqref{eq:budget} gives conditional mean at most $2H_*$ for $K_t$.
Using $e^u\le1+2u$ for $0\le u\le1$ and iterating conditional
expectations gives
\[
 \E\exp\left(\frac1M\sum_{t=1}^{T_*}C_t\right)
 \le \exp\left(\frac{6LT_*}{M}\right).
\]
Hence the probability that the table and the steps together need
more than $B=nL+6LT_*+Ma$ requests is at most $e^{-a}\le2^{-a}$.

\head{Cost of a stopped prefix}
Serve up to $B$ requests, subject also to the attempt limit below.
Stop when another request or attempt would exceed its limit.
Let $s$ count completed requests in any prefix. At every local
refresh the number of chords found so far is at most the number
of completed report requests plus one. Indeed, the next search
begins only after the previous request succeeds. The last deletion
may already have taken place when either cutoff fires. Entry to
a kernel has paid $L-4\ge L/3$ requests. This covers the extra
search and deletion, the exhaustion test, the constant work per
level and the at most three reports on a move. Charge a restoration to its
deletion. On a cutoff we discard the workspace immediately.

A redraw commits only after paying for all its new bits. Redrawing
$s'$ entries of a row pays $Ls'$ requests, enough to revisit those
columns at every level. A full redraw pays $nL$, enough to
reset all levels. Thus the initial build and all subsequent
updates, searches and array operations cost $O((nL+s)H_*^2)$ by
Lemma~\ref{lem:prefix}, summed over the intervals between resets.
This argument also covers a partially generated redraw.

\hypertarget{integers}{}\head{Generating bounded integers}
Read $\lceil\log_2 r\rceil$ fair bits as a nonnegative integer and
reject it if it is at least $r$. Return one plus the accepted value.
This avoids reduction modulo $r$. A size-one request takes one attempt and no bits. For fixed $r$
the accepted index is uniform independently of the number of attempts.
In particular a change of indexing preserves the joint law of the
choice and its cost. Every attempt succeeds with conditional
probability at least $1/2$. Pad a finished computation with successes
and let $S_j$ be the number of successes in $j$ attempts. Then
$\E 2^{-S_j}\le(3/4)^j$. Allow $j=4(B+a)$ attempts.
Needing more implies $S_j<B$, an event of probability at most
$2^B(3/4)^j\le2^{-a}$. The sizes are at most $n+3L+1$,
so each attempt costs $O(H_*)$ time. Counting both cutoffs and the
initial mixing error gives total variation at most $3\cdot2^{-a}$
by coupling to the ideal walk. This is at most $2^{-q}$.
The total time is $O((nL+B)H_*^2)=O(nH_*^6(H_*+q))$.

Each level has $O(n)$ vertices and edges. The connectivity structure
uses $O(n)$ words per level \cite[Proposition 2]{Thorup00}.
The additional walks, arrays, stored bits and restoration lists use
$O(nL)$ words. Coins and counters are processed online, and the
algorithm keeps only the current state and a fallback tour.
\end{proof}

The pools in Lemma~\ref{lem:prefix} have capacities independent of
the number of updates. In particular a single long run on a
degree-two input needs no timestamp or slot index that grows with
the update history. The global counters use the stated word width.

\section{Changing the wiring between rounds}\label{sec:degree}

Let $h=\lceil\log_2(2m)\rceil$ and let
$q=\lceil\log_2(1/\eps)\rceil$ be the requested precision.
A direct reduction to degree two
can choose a network large enough for the final tolerance
\cite[Section 6]{Anari26}. We keep the network size independent of
$q$. The key is to \emph{start each round with a lift of the current
tour}. We choose the output wiring to make this possible. The resulting
ideal round preserves the uniform law exactly, even for networks whose
permutation probabilities are far from uniform.

\subsection{A round of the algorithm}

Suppress paths through vertices of degree one, recording the arc lists
for later expansion. This is a bijection on tours. If all vertices have
degree one, or if suppression leaves only one vertex of degree two
and no other vertices, return the unique cyclic tour.
Leave degree-two vertices unchanged and use the following construction
at each vertex of degree $D\ge3$, indexing its incoming and outgoing
arcs separately by $[D]$. If no vertex needs replacing, the wiring is
empty. We may still use the same sequence of rounds, or apply
Theorem~\ref{thm:two} directly.

\head{Switch locations}
Use $D$ directed wires. A switch on two wires is a vertex of degree
two, with local transitions that either exchange the wires or pass both
through. Following the construction of \cite[Section 6]{Anari26}, first
put switches on $(1,2),(2,3),\ldots,(D-1,D)$ in order. Append
\[
 t_D=2(D-1)(4h+6)
\]
switches on independent uniform unordered pairs of distinct wires.
Write $G$ for all switch locations, keeping the wires and switches
labeled, and $r$ for the total number of switches. At vertex $v$,
a string of settings $z_v$ induces a permutation $p_v(z_v)$ from the
input wires to the output wires. Its conditional distribution for
independent fair bits is denoted $p_{G,v}$.

\head{Output wiring}
Let $\sigma_{x,v}$ be the local transition of the current tour $x$.
Draw $z$ uniformly in $\bit^r$. At every replaced vertex connect
output wire $a$ to outgoing arc $\rho_v(a)$, where
\begin{equation}\label{eq:reroute}
 \rho_v=\sigma_{x,v}\circ p_v(z_v)^{-1}.
\end{equation}
The switch settings $z$ and the unchanged local transitions specify
a tour $\widetilde x$ on the expanded graph $G_\rho$. In fact, the
path taken by each original arrival ends at its designated original
successor. Each network is acyclic along the wires and all segments
are traversed. Hence the lifted successor permutation is a single
cycle. The first $D-1$ switches ensure every wire meets a switch.

\head{Inner steps}
Start the ideal degree-two walk at $\widetilde x$ with an independent
fair table. Run $T_*$ steps as in Section~\ref{sec:time} using
$a=h+4$, without either cutoff. Use any fixed reference tour for each
labeled expanded graph. Contract each network to its local transition
and retain the resulting tour. The networks and the table are discarded.
Use fresh randomness in the next round. Write $K$ for this one-round
kernel on original tours.

\subsection{Invariance and contraction}

\begin{lemma}[Rewiring]\label{lem:wire}
The uniform law $\mu$ on the original tours is stationary for $K$.
With $\gamma_v=\E_G\|p_{G,v}-\operatorname{Unif}(S_{d_v})\|_{\TV}$
for each replaced vertex $v$ of degree $d_v$,
\[
 \sup_{x,x'}\|K(x,\cdot)-K(x',\cdot)\|_{\TV}
       \le 2\sum_v\gamma_v + 2^{1-a}.
\]
\end{lemma}

\begin{proof}
Fix the locations $G$. There is a bijection
\begin{equation}\label{eq:bijection}
 \Omega\times\bit^r\ \longleftrightarrow\
   \bigsqcup_\rho\{\rho\}\times\Omega(G_\rho),
 \qquad (x,z)\longmapsto(\rho,\widetilde x).
\end{equation}
For the inverse, read the settings from the local transitions of the
expanded tour, retain those at unchanged vertices and contract the
wires. There are no cycles confined to a network, so the projection is
a tour. Its local permutation at $v$ is $\rho_v\circ p_v(z_v)$, giving
back \eqref{eq:reroute}. This also accounts for original loops and
parallel arcs.

If $x$ is uniform, so is the pair $(x,z)$. Conditional on $\rho$, the
expanded tour is therefore uniform on $\Omega(G_\rho)$, even though the
wiring itself need not be uniform. With the independent table the inner
walk starts in stationarity. It leaves this conditional law unchanged.
Applying the inverse bijection and discarding the settings proves
stationarity of $K$.

For any two inputs $x,x'$, draw common locations $G$.
At each vertex the law of $\rho_v$ for a fixed input is the image of
$p_{G,v}$ by inversion and left multiplication. Both preserve distance
to uniform. The triangle inequality and a product coupling bound the
probability of different wirings by twice the sum of these distances,
averaging to at most $2\sum_v\gamma_v$. On matching wirings, condition
on both lifts. These need not agree. The inner walks use fresh tables
and both end within $2^{-a}$ of uniform on the same expanded tours
by \eqref{eq:mix} and the choice of $T_*$. Their projected outputs can
therefore be coupled to disagree with probability at most $2^{1-a}$.
\end{proof}

Appendix~\ref{sec:switches} proves the average bound
\begin{equation}\label{eq:wire-error}
  2\sum_v\gamma_v \le 2^{-h-3}.
\end{equation}
This suffices without a simultaneous pointwise estimate for all
permutations. In particular, the proof never conditions an approximately
uniform set of local permutations on the event of forming one cycle.

\subsection{Global precision and work}\label{sec:work}

\begin{proof}[Proof of Theorem~\ref{thm:main}]
Run $R_*=\lceil(q+2)/h\rceil$ rounds from a fixed initial tour.
Lemma~\ref{lem:wire} and \eqref{eq:wire-error} bound the one-round
disagreement probability by $2^{-h-2}$. Couple with a stationary
copy, using common randomness after agreement. The ideal final error
is at most $2^{-hR_*}\le2^{-q-2}$.

The expanded size $n$ is fixed by the degree list. Each replaced
vertex contributes $(D-1)(8h+13)$ switches, so $n\le22mh$,
$H_*\le8h$ and $T_*=O(nh^4)$. Each random pair uses two requests.
Choose the first wire uniformly and index the remaining wires by
skipping that wire. Retain the order to name the ports. Swapping these
names affects neither the switch nor its distribution. There are at most
$2n$ pair requests, at most $n$ setting bits and $nL$ initial table
bits per round. The permutation of a network can be computed in
linear time in its size by keeping a terminal on each wire and
exchanging array entries at the selected switches.

Apply both cutoffs of Section~\ref{sec:time} \emph{once for the entire
run}. Put $a'=q+2$ and allow
\[
 B_*=R_* n(L+3)+6L R_*T_*+2nL a'
 \quad\text{requests and}\quad 4(B_*+a')\quad\text{attempts}.
\]
The conditional exponential moment bound applies to the concatenation
of the inner steps. Before the first step of each round the history
includes the new graph, lift and table. The first term of $B_*$
covers all the setup requests. The largest request size is at most
$n+3L+1\le 2^{12h}$. On either cutoff return the original initial
tour. Thus coupling to the ideal procedure costs at most $2\cdot2^{-a'}$,
giving total error at most $3\cdot2^{-q-2}$.

Construct the initial tour and suppress paths once in $O(m)$ time.
Retain the compressed arc indices between rounds. There are at most
$2n$ such arcs, since each survives as a distinct arc of the expansion.
Charge $O(nL)$ elementary operations per started round for building
the structures and projecting a completed tour. Lemma~\ref{lem:prefix}
applies separately to every level between resets. The stopped-prefix
argument in Section~\ref{sec:time} holds across rounds, since both
counters are global. Thus each operation costs $O(H_*^2)$ amortized
over the executed prefix. Since $hR_*\le q+2+h$, we have
$B_*+m=O(mh^5(h+q))$.
Including the $O(h)$ time per attempt and $O(m)$ time for restoring
paths, the total is $O(mh^7(h+q))$. The counters fit the stated word
size. Reusing storage gives $O(nL+m)=O(mh^2)$ words.

\hypertarget{division}{One} can compute $R_*$ by subtracting $h$ from $q+2$ until the
remainder is smaller than $h$, counting a final nonzero remainder
once. This takes $O(1+R_*)$ operations and a constant number of
words. Halving an interval in a search uses a shift.
Since $h+q=O(\log(2m/\eps))$ and $2^{-q}\le\eps$, these are the
claimed bounds.
\end{proof}

\begin{proof}[Proof of Corollary~\ref{cor:trees}]
We recall the last-exit argument of the BEST theorem \cite{BEST51}.
Fix an outgoing arc of the specified root $r$ and start the cyclic
tour there. Take the last outgoing arc of every vertex except $r$.
Following these arcs strictly increases exit times until reaching $r$,
so they form a spanning in-arborescence.

Conversely, fix such a tree. Order the outgoing arcs at each nonroot
with its tree arc last. At $r$ put the specified arc first. Starting at
$r$, take the next unused arc in the local order. Balance permits a
stop only at $r$. At that time the unused arcs are balanced. If a
nonroot has an unused exit, its tree arc is unused. Following tree arcs
then forces an unused exit at $r$, a contradiction. This proves the
bijection with the choices of orders. Each tree has
$\prod_v(d_v-1)!$ preimages, where $d_v$ is the outdegree in the
original graph. Projection costs $O(m)$ and preserves the error bound.
Reverse all arcs to obtain the assertion for out-arborescences.
\end{proof}

\appendix
\section{The distribution of a random wiring}\label{sec:switches}

For \eqref{eq:wire-error} we use Mironov's shared-schedule collision
identity \cite[Lemma 2.1]{Mironov}. There the endpoints are sampled
independently, allowing coincidence. Here each switch uses two distinct
wires. We include the short calculation to specify the holding
probability and the order of conditioning.

\subsection{A collision identity}

Consider just the $t=t_D$ random switches at a vertex of degree $D$.
Let $p$ be the law of their permutation under fair settings conditional
on their locations. Let $U_D$ be uniform on $S_D$. Run two independent
strings of settings on these locations. Write $P_j,P'_j$ for the
permutations after $j$ switches, starting from the identity. If the next
switch is a transposition $\tau$ with bits $b,b'$, then
\[
 P_{j+1}^{-1}P'_{j+1}
   =(P_j^{-1}\tau^{b\oplus b'}P_j)(P_j^{-1}P'_j).
\]
When averaging over locations, the first factor conditional on the past
is the identity with probability $1/2$ and a uniform transposition
otherwise. Thus the relative permutation follows the lazy
random-transposition walk $K_D$. Conditional on locations, the final
permutations coincide with probability $\sum_\sigma p(\sigma)^2$.
Consequently
\begin{equation}\label{eq:collision}
 \E_G\chi^2(p\Vert U_D)
 =D!\Pr(P_t^{-1}P'_t=\mathrm{id})-1
 =\operatorname{tr}(K_D^t)-1 .
\end{equation}
Here $\chi^2(p\Vert U_D)=D!\sum_\sigma p(\sigma)^2-1$, and all diagonal
entries of $K_D^t$ agree. The initial $D-1$ switches convolve $p$ with
a probability distribution and cannot increase its distance to uniform.
Cauchy--Schwarz now gives
$2\gamma_v\le(\operatorname{tr}(K_D^t)-1)^{1/2}$.

\subsection{A trace bound from functions of a few positions}

We use a standard bound on the random-transposition spectrum
\cite[Corollary 21]{FOW}, stated by coordinate degree in
\cite[Lemma 7.10]{FKLM}. We give an elementary proof to keep track
of our normalization. See also the character-sum bound in
\cite[Lemma 23]{Anari26}. Let
$T_{ab}f(\sigma)=f(\sigma\circ(a\,b))$ on real functions with the
uniform inner product and put
\[
 \mathcal L_D=\sum_{a<b}(I-T_{ab}),\qquad
 K_D=I-\mathcal L_D/(D(D-1)).
\]
Left and right transpositions give the same kernel.
For $S\subseteq[D]$ let $\mathcal L_S$ sum only pairs in $S$.
For $T\subseteq S$ write $A_T f$ for the average of $f$ over permutations
of the positions in $T$. It is the conditional mean given all images
outside $T$.

\begin{lemma}\label{lem:coordinate}
Let $f\ne0$ be an eigenfunction of $\mathcal L_S$ with eigenvalue
$\lambda$, where $s=|S|\ge1$. Choose a largest $T\subseteq S$ for
which $A_T f\ne0$. With $j=s-|T|$ we have $\lambda\ge js/2$.
\end{lemma}
\begin{proof}
Induct on $s$. Every summand in $\mathcal L_S$ is positive semidefinite,
so $j=0$ is immediate. A singleton leaves $f$ unchanged. Hence $j<s$,
and we can take $j>0$. Write $g=A_T f$ and $B=S\setminus T$.
The average commutes with $\mathcal L_S$ since conjugation by a
permutation of $T$ preserves the set of transpositions on $S$. Thus
$g$ is an eigenfunction with the same eigenvalue. Internal swaps in $T$
fix $g$. For $i\in B$, group permutations of $T\cup\{i\}$ by the image
of $i$. Maximality gives
\[
 g+\sum_{u\in T}T_{iu}g=(|T|+1)A_{T\cup\{i\}}f=0 .
\]
Consequently $\mathcal L_B g=(\lambda-j(|T|+1))g$.
Choose a largest $U\subseteq B$ with $A_U g\ne0$. Since $T,U$ are
disjoint, $A_U A_T=A_T A_U$, so $A_U f\ne0$ and $|U|\le |T|$.
Induction on $B$ gives
\[
 \lambda\ \ge\ j(|T|+1)+(j-|U|)j/2
       \ \ge\ j(|T|+j)/2 .
\]
The last inequality uses $|U|\le |T|$, and $|T|+j=s$ gives the claim.
\end{proof}

For $j<D$, record the sums of $f$ on the events specifying the images
of $j$ positions. The resulting linear map has at most $D^{2j}$
coordinates. Its kernel is invariant under $\mathcal L_D$, since a swap
just permutes the tests. The map detects every nonzero eigenfunction with
$\lambda<(j+1)D/2$ by the lemma. Indeed, a nonzero average fixes at
most $j$ images, and we can sum over any extra images. For $j=D-1$
the map detects every function. It is thus injective on the corresponding
spectral subspace. Otherwise its kernel there would be a nonzero
invariant subspace and would contain an eigenfunction by symmetry.

Group the eigenvalues by $j=\min\{D-1,\lfloor2\lambda/D\rfloor\}$.
Each group has size at most $D^{2j}$, with only the constant mode in
group zero. Since $K_D$ averages the orthogonal projections $(I+T_{ab})/2$, its
eigenvalues are nonnegative. Lemma~\ref{lem:coordinate} yields
\[
 \operatorname{tr}(K_D^t)-1
 \le\sum_{j=1}^{D-1} D^{2j}\exp\big(-tj/(2(D-1))\big)
 \le\frac{\xi_D}{1-\xi_D},\qquad
 \xi_D=D^2\exp\big(-t/(2(D-1))\big).
\]
For $t=2(D-1)(4h+6)$, $\xi_D\le D^2 2^{-4h-6}<1/2$.
By \eqref{eq:collision},
$2\sum_v\gamma_v\le\sqrt2\sum_v d_v 2^{-2h-3}\le2^{-h-3}$,
using $\sum_v d_v\le m\le2^{h-1}$. This proves \eqref{eq:wire-error}.

\section{Two limitations of simpler reuse rules}\label{sec:obstructions}

We examine the bias from reusing a random ranking and the cost of
fixing refresh addresses in advance. A cyclic word with each symbol
occurring twice denotes the degree-two graph with a distinct arc from
each position to the next, including the last to the first. The word
itself specifies a reference tour.

\subsection{A fixed random ranking can introduce bias}

Draw a uniform total order of the labels once. At each step independently
draw a uniform initiator $i$ and take the earliest member of $R_i(x)$
in this order, allowing $i$ itself. If the order were fresh, this would
implement $P$. Write $P_\sigma$ for the kernel with fixed order $\sigma$.

\begin{proposition}\label{prop:rank}
From a uniform initial tour independent of the ranking, the output of
this rule can be at total variation distance $1/144$ from uniform after
two steps and $1/60$ in the limit. On a family of connected examples
the limiting distance tends to one.
\end{proposition}
\begin{proof}
Use the word $a\,b\,a\,c\,d\,b\,c\,d$, with bits $1,2,4,8$ assigned to
$a,b,c,d$ respectively. Computing the successor cycles gives the feasible
masks $0,3,6,10,12,15$. Toggling each possible bit in an intermediate
mask gives the following repairs.
\[
\begin{array}{c|cccc}
 \text{intermediate mask} & 1,13 & 2,14 & 4,8 & 7,11\\ \hline
 \text{repairs} & ab & abcd & bcd & acd
\end{array}
\]
Xor with $12$ preserves the repair rule, so the quotient states are
$A=\{0,12\}, B=\{3,15\}, C=\{6,10\}$. Each pair retains equal probabilities
from a uniform start. Write $e$ for the earlier of $c,d$. The table gives
the three orders with $a$ before $b$. Exchanging $a,b$ conjugates the
quotient kernel by the swap of $A,B$. For each row the three triples
are the rows of $4P_\sigma$ on the quotient. They follow by trying
the four initiators using the repair table.
\[
\begin{array}{c|c|ccc|c|c}
 \text{order}&\text{count}&A&B&C&\text{stationary law}&
      \Pr(C\text{ at step }2)\\ \hline
 abe&2&(1,1,2)&(1,1,2)&(0,2,2)&(1,3,4)/8&24/48\\
 aeb&4&(3,1,0)&(1,1,2)&(1,2,1)&(5,3,2)/10&11/48\\
 eab&6&(3,0,1)&(1,2,1)&(1,1,2)&(3,1,2)/6&16/48
\end{array}
\]
Each quotient kernel is irreducible with a self-loop. The stationary
laws follow by multiplication. After averaging the original 24 orders,
$A$ and $B$ have equal masses. The mass of $C$ is $47/144$ after two
steps and $19/60$ in the limit, compared with $1/3$ under uniformity.
This gives the two stated distances. One step preserves uniformity after
averaging since $\E_\sigma P_\sigma=P$.

Concatenate $k$ copies of the word on disjoint alphabets into one cycle.
Each block has one entering and one leaving arc. Its transitions give
a through path and possibly some internal cycles. Thus the tour space
is a product, and a toggle can be repaired only in its own block.
A uniform order restricts to independent uniform orders on the blocks.
Conditionally on the orders the quotient process updates one uniform
block at a time. Its stationary law is the product of the respective
stationary laws. Averaging over the orders still gives a product.
In the limit the frequency of $C$ therefore has mean $19/60$ instead
of $1/3$. Testing at the midpoint $13/40$ and using Hoeffding's
inequality gives distance at least $1-2\exp(-k/7200)$.
\end{proof}

\subsection{Refreshing preassigned bits can cost quadratically many changes}

Consider a single nested table as in Section~\ref{sec:lift}, initially
independent and fair. A refresh replaces one bit by an independent
fair bit. Its address sequence may be random but must be independent
of the initial and replacement bits. Batches cost their number of
bits and can be expanded one bit at a time. The algorithm can stop
at any prefix of this sequence. No relabeling of the table is allowed.
It can make arbitrarily many moves, choosing them adaptively, provided
each move uses a level with exactly two active repairs and toggles them.
The starting tour is fixed and the output is the current tour.

\begin{proposition}\label{prop:refresh}
For every $n\ge2$ there is a graph on $n$ vertices on which every
such rule using at most $b_0$ bit refreshes has error at least
\[
  1-2e^{-n/8}-8/n-20b_0/n^2 .
\]
In particular a fixed error below one requires $\Omega(n^2)$ bit
refreshes on this family.
\end{proposition}
\begin{proof}
Use the word $1,\ldots,n,1,\ldots,n$. After switching $k>0$ labels,
contract the runs through the unswitched positions. On the $2k$
remaining occurrences the successor adds $k+1$ modulo $2k$.
It has $\gcd(2k,k+1)=\gcd(2,k+1)$ cycles. Hence feasible strings
are exactly those of even parity, including the reference tour.
Every label repairs every initiator. A move requires a level of size two.
By nesting all levels of any one size have the same members.

Condition on the entire address sequence and complete it to $b_0$
refreshes even if the algorithm stops early. Every table snapshot
individually has the fair product law. A refresh at label $v$ changes
each level by at most the addition or removal of $v$. If a new pair
appears by addition, $v$ belongs to the unique size-two set after
the change and the old bit was zero. These two events are independent
because the old bit was discarded. Their joint probability is at most
$1/n$ by exchangeability. For removal, $v$ belongs to the unique
size-three set before the change and the new bit is zero, with joint
probability at most $3/(2n)$. A missing set counts as empty.

At most one new pair appears per change. Let $S$ be the union of all
pairs seen in this extended history. Then $\E|S|\le2+5b_0/n$.
The Hamming distance of the output from the starting tour is at most
$|S|$. By Markov's inequality it exceeds $n/4$ with probability at most
$8/n+20b_0/n^2$. Under the target it is a fair binomial conditioned
on even parity, so the probability of distance at most $n/4$ is at most
$2e^{-n/8}$. Comparing these events proves the claim.
\end{proof}

Sampling a uniform tour on this family takes just a uniform
even-parity string. The quadratic lower bound depends on the
restriction to preassigned addresses. In $Q$, earlier rows determine
which positions may be refreshed in a later row. Under the reference
law these choices are independent of the row being refreshed.

\subsection{An exact one-step comparison}\label{sec:probplot}

Here are the probabilities in Figure~\ref{fig:pairs}. Work on the
graph of Proposition~\ref{prop:refresh}, with a fresh fair table.
The left panel is
$\binom n2 p^2(1-p)^{n-2}$ for $p=2^{-\ell}$.
For the right panel $n$ is a power of two and $p=2/n$.
Let $K=|A_\ell|$ and condition on $K=k\ge3$.
Consider the event that $|A_{\ell+1}|\le1$ before the update
and $|A_{\ell+1}|=2$ afterwards. By nesting, no pair was available
anywhere before this event.

The probabilities of this event together with $K\ge3$ are
\[
 \sum_{k=3}^n \Pr(K=k)\,
        \frac1k\frac{k+1}{2^k}\frac{\binom k2}{2^k}
 \quad\text{and}\quad
 \sum_{k=3}^n \Pr(K=k)\,
        \frac{k}{n}\frac14\frac{k-1}{2^{k-1}},
\]
for $U_\ell$ and a preassigned bit of row $\ell$, respectively.
The first formula uses the refresh probability and independent old
and new rows on the active set. The second requires that the chosen
label be active, its bit change from zero to one, and exactly one of
the other active bits be one. Each kernel redraws at most one bit in
expectation. The $k=3$ term alone in the first sum tends to
$1/(12e^2)$. The second sum is at most $\E K/n=2/n$.
These statements concern a single update from the reference law.
They do not assume that the table stays fair conditional on the tour
during mixing.

\section{Sharp refresh costs on the interlaced example}\label{sec:sharp}

How much can a sampler save by choosing which bits to refresh
after inspecting the table? On the graph of Proposition~\ref{prop:refresh},
we determine the optimal cost in batches and bit writes for each
of the two scheduling rules below.

\head{Rules}
Start from a fixed tour and an independent fair table. In a batch,
choose a set $S$ of bit addresses and overwrite them with fresh
independent fair bits. Charge $1+|S|$, including a unit for an empty
batch. Between batches, including before the first, one may inspect the
table and make any number of moves on pairs exposed by the table.
An exposed pair is a set $A_\ell$ of size two. The output must be the
current tour. The initial table, inspections, auxiliary randomness and
moves are free in this cost measure.

A policy may stop early. It specifies a continuation of the updates
past the stop. For a \emph{preassigned} policy the entire schedule of
addresses is independent of the initial and replacement bits. For an
\emph{adaptive} policy the table in the continuation must have its
fair product law after each deterministic number of batches. This
includes preassigned schedules. There is no such requirement at
the stopping time. In either model each batch chooses its addresses
before seeing that batch's replacement bits.

\begin{proposition}\label{prop:sharp}
For any fixed total variation tolerance in $(0,1)$, the optimal
worst-case costs are $\Theta(n^2)$ for preassigned schedules and
$\Theta(n\log n)$ for adaptive schedules. The same orders hold
for the optimal expected costs of exact sampling in these models.
\end{proposition}

\begin{proof}
Write the output as the starting bit string with an even set of
coordinates toggled. The uniform target corresponds to a uniform
even set. All estimates below are for sufficiently large $n$.

\head{Lower bounds}
For preassigned batches, expand the writes one at a time. This can
only add opportunities to see a pair. Proposition~\ref{prop:refresh}
applies, using the first $b$ writes of the extended schedule at
budget $b$.

For an adaptive schedule take $r=\lfloor(\log_2 n)/2\rfloor$.
At each deterministic batch index, $|A_r|$ is binomial with mean
at least $\sqrt n$. If a pair is exposed at any depth at most $r$,
then $|A_r|\le2$. By a binomial tail bound and a union bound, with
probability $1-o(1)$ no such pair appears in the first $n^2$ batches,
including the initial table. Each label used by a move must then have
had all its first $r$ bits equal to one at some time. The expected
number of labels starting with fewer than $r/4$ zeros in these rows
is $o(n)$, again by a binomial tail bound. With probability $1-o(1)$
there are fewer than $n/16$ such labels. All others used by moves
cost at least $r/4$ writes apiece. At budget $nr/32$ the Hamming
distance is therefore less than $n/4$ with probability $1-o(1)$.
Under uniformity this event has probability $o(1)$.

\head{A common stopping rule}
Draw $K$ independently from $\operatorname{Bin}(n,1/2)$ conditioned
on even parity. One can take the weight of $n-1$ fair bits followed
by their parity bit. At designated inspections accept the exposed pair
if both labels are unused. Toggle both, mark them used and stop after
$K/2$ acceptances, with an immediate stop for $K=0$. The update
schedules below ignore acceptances and continue indefinitely.
All choices are equivariant under permutations of the labels. Hence
conditional on $K$, the set of toggled labels at completion is uniform
among the $K$-sets. It suffices to prove the expected cost bounds.

Put $r'=\lceil\log_2 n\rceil$ and $B=2^{r'}$. Both schedules use
windows starting with a fresh draw of the first $r'$ rows. They
inspect only level $r'$. Write $s$ for the number of unused labels
at the start of a window. For counting progress, continue greedily
to its end even if the quota would be reached within the window.

\head{Preassigned windows}
After the fresh draw, replace rows in order, one full row per batch.
Inspect after $j=0,3,6,\ldots<r'$ rows have been replaced. Each
window costs $O(nr')$. At any inspection the probability of seeing
exactly two active labels, both among the original $s$, is
\[
 \binom{s}{2}B^{-2}(1-1/B)^{n-2}.
\]
For $s\ge n/4$ this is bounded below by a positive constant. Conditional
on the identities of this pair and the current table, either member
was active $3a$ replacements earlier with probability $2^{-3a}$
per member. The old, discarded bits are independent of this table.
The chance that either member was active at any earlier inspection
in the window is at most $2\sum_{a\ge1}2^{-3a}=2/7$.
The expected number of new pairs is therefore $\Omega(r')$.

\head{Adaptive windows}
Regard the first $r'$ bits of each label as its random address in
one of $B$ bins. We aim to expose each bin in turn at level $r'$.
Traverse a complete binary tree of depth $r'$ in depth-first order.
At an internal node of depth $j$ visit its first subtree, complement
the bits of row $j$ on $A_j$, then visit its second subtree. At
each leaf inspect $A_{r'}$. If all complements succeed, the two
subtrees partition the arriving labels according to their original
bit at row $j$. Descendants change only later bits of labels in
their own branch. Induction thus gives one leaf for every original
bin, with no restoration needed.

Here is how to implement each complement using only the permitted
writes. Use $R=2r'+3$ batches. In each batch redraw the positions
of $A_j$ in row $j$ that have not yet changed value in this node.
Leave a bit alone once it changes. Even an unsuccessful window
makes only legal moves. Equivalently, each redraw adds a fresh fair
bit modulo two. Assign such independent bits in advance to every
node, attempt and label, including unused ones. The algorithm reads
them only when needed. With probability at least
$1-n(B-1)2^{-R}\ge3/4$, every label at every node has a one in
these $R$ trials. This sufficient event is independent of the initial
bin assignments in the window.

The schedule has a deterministic number of batches. Fixing these
addition bits, each batch flips a subset of positions determined by
the earlier rows and the fixed bits. This transformation is invertible,
so every deterministic snapshot has the fair product law. At a node
of depth $j$ the expected active count is $n2^{-j}$. Each active label
costs at most two writes in expectation, by the fresh trials at that
node. Summing over $2^j$ nodes at depth $j$ and including all batch
charges gives expected cost $O(nr')$ per window, even allowing failures.

The expected number of bins containing just two of the original $s$
unused labels and no others is
\[
 \binom{s}{2}B^{-1}(1-1/B)^{n-2}.
\]
On the sufficient event all these pairs are accepted, since the bins
are disjoint. Thus the expected gain is $\Omega(n)$ for $s\ge n/4$.

\head{Total cost}
Fix $K\le3n/4$. Before any unfinished window $s\ge n/4$.
If the conditional expected gain in a full window is at least $g$,
the expected number of windows is at most $n/(2g)$. Indeed sum the
gains up to the earlier of completion and a deterministic window limit,
including the entire last window. Their sum is at most $n/2$.
Let the limit tend to infinity. This gives $O(n/r')$ preassigned
windows and $O(1)$ adaptive windows. For arbitrary $K$ the first
inspection of each unfinished window alone succeeds with probability
$\Omega(n^{-2})$, giving $O(n^3)$ windows in expectation.
The latter cost is negligible after multiplication by
$\Pr(K>3n/4)\le 2e^{-n/8}$. At each window start the expected
cost of a full window is $O(nr')$ conditional on the past. Summing
gives the claimed expected costs.

Stop before a batch would exceed a deterministic budget and return
the current tour. By coupling, the additional error is bounded by the
probability of exceeding the budget in the original procedure. Markov's
inequality converts the expected upper bounds to worst-case bounds
for any fixed tolerance. It also converts the fixed-tolerance lower
bounds to lower bounds on the expected cost of any exact sampler.
\end{proof}

\section{What an exact inner sampler can leave biased}\label{sec:conditioning}

Fix a layout of the switches, choose the output wiring independently
and uniformly, draw an \emph{exactly} uniform expanded tour, and project.
We call this the independent rule. We average over the random wiring
\emph{after} normalizing the law within each expanded graph. Even when
the input ports are independently shuffled too, this rule can have
nonzero bias. We give a second-moment bound and a family for which
the dependence on the number of switches is sharp.

\subsection{Two ways to average the same conditional laws}

Write $i$ for the layout and wiring together, with law $r$ under the
independent rule. Include any preliminary input shuffles in the layout.
Suppose the fibers are nonempty. For $x\in\Omega$ set
\[
 w_i(x)=\prod_v d_v!\ p_{G,v}(\rho_v^{-1}\circ\sigma_{x,v}),
 \qquad Z_i=\E_\mu w_i,\qquad
 \nu_i(x)=\mu(x)w_i(x)/Z_i.
\]
The product runs over replaced vertices. Here input shuffles, if any,
are absorbed in $p_{G,v}$. Counting settings shows that $\nu_i$ is
the projected uniform law for this fiber. For every fixed $x$ we have
$\E_r w_i(x)=1$ by uniform output wiring. Independent layouts at the
vertices give
\[
 \kappa=\E_r(w_i(x)-1)^2
       =\prod_v\big(1+\E_G\chi^2(p_{G,v}\Vert U_{d_v})\big)-1 .
\]
The second moment is the same for every $x$. The independent rule
outputs $\bar\nu=\E_r\nu_i$. Equation~\eqref{eq:reroute} selects
$i$ with law $r(i)w_i(x)$ from $x$. With exact inner sampling this
gives the kernel $K_\infty(x,\cdot)=\E_r[w_i(x)\nu_i]$. It is the
two-step conditional sampler for the joint law
$\mu(x)r(i)w_i(x)$, a standard data augmentation construction
\cite{LWK}. Under a uniform starting tour the fiber law is $r(i)Z_i$.

\begin{lemma}\label{lem:quadratic}
The independent rule and the exact conditional kernel satisfy
\[
 \|\bar\nu-\mu\|_{\TV}\le\kappa,\qquad
 \sup_{x,y}\|K_\infty(x,\cdot)-K_\infty(y,\cdot)\|_{\TV}\le 2\kappa.
\]
\end{lemma}
\begin{proof}
For any event $E$, let $u_i=\nu_i(E)-\mu(E)$. Then
$u_i=\E_\mu[(w_i-1)(\ind_E-\nu_i(E))]$. Hence
$\E_r u_i^2\le\kappa$ by Cauchy--Schwarz, and
$\E_r(Z_i-1)^2\le\kappa$ by Jensen. Since $\E_r Z_i\nu_i=\mu$,
the first difference on $E$ is $\E_r[(1-Z_i)u_i]$. For the second
difference use $\E_r[(w_i(x)-w_i(y))u_i]$. Apply Cauchy--Schwarz
to both expressions. To bound $w_i(x)-w_i(y)$ in $L^2(r)$,
subtract one from both weights and use the triangle inequality.
\end{proof}

An inner sampler accurate to $\eta$ for each starting lift adds at
most $2\eta$ to the second bound. Section~\ref{sec:degree} uses a
direct coupling that also suffices for the stated complexity.

\subsection{A seven-arc example}

Take three vertices $A,B,C$ with the following labeled arcs.
\[
\begin{array}{c|ccccc}
 \text{labels}&0,1&2&3&4&5,6\\ \hline
 \text{arcs}&A\to B&A\to C&B\to A&B\to C&C\to A
\end{array}
\]
Only $A$ is replaced. Order its inputs as $(3,5,6)$ and its outputs as
$(0,1,2)$. Let $E$ be the event that arc $3$ is immediately followed
by arc $2$. Fix the local permutation $\sigma$ at $A$. The numbers
of completions at $B,C$ are
\[
 \begin{array}{c|rrrrrr}
 \sigma &012&021&102&120&201&210\\ \hline
 \#\text{completions}&1&1&1&1&2&2 .
 \end{array}
\]
Indeed, start with arc $3$. If the next arc is $2$, either order
at $C$ works, and the first arrival at $B$ must leave along $4$.
Otherwise the first visit to $B$ must again use $4$, and $C$ must
return along the arc whose successor at $A$ is $2$. This determines
both choices. Thus $\mu(E)=1/2$.

Given the layout and both port assignments, let $P$ be the probability
that input $0$ reaches output $2$ under independent fair settings,
\emph{before} imposing the tour constraint. The completion counts
give $\nu_i(E)=2P/(1+P)$. Uniform output assignment gives $\E P=1/3$.
Writing $\delta=1/2-\bar\nu(E)$, we obtain the exact identity
\begin{equation}\label{eq:dyadic-bias}
 \delta=\frac98\E\frac{(P-1/3)^2}{1+P},
 \qquad \frac9{16}\Var(P)\le\delta\le\frac98\Var(P).
\end{equation}
For the identity, subtract the tangent at $1/3$ from $2P/(1+P)$.
If the input assignment is independently uniform too, swapping the
parallel copies in either pair acts transitively on the local
permutations in each column class of the table. All completions of
a given permutation receive equal weight. Thus $\|\bar\nu-\mu\|_{\TV}
=\delta$.

\begin{proposition}[Precision of independent projection]\label{prop:seven}
Take $k$ copies of the example, replacing arc $3$ of copy $j$ by
$B_j\to A_{j+1}$ with cyclic indices. Use independent uniform input and
output assignments and independent copies of the same layout law.
Use at most $S\ge2$ fair binary switches per copy. The smallest
possible total variation error of the independent rule on this family is
\[
 \Theta\big(\min\{1,\sqrt{k}\,4^{-S}\}\big).
\]
It is achieved up to constants by alternating the pairs $(0,1),(1,2)$.
Using those first two switches and $t=S-2$ independent uniform pairs
afterwards gives error $\Theta(\min\{1,\sqrt{k}\,2^{-t}\})$.
\end{proposition}

\begin{proof}
For a fixed layout and input, write $n_0,n_1,n_2$ for the counts
of settings ending on each wire, padding with unused bits if needed.
Their sum is $2^S$. Since $3$ does not divide $2^S$, the sum
of squared deviations of the counts from $2^S/3$ is at least
$2/3$, attained for counts differing by at most one. Averaging
over the output assignment gives $\Var(P)\ge(2/9)4^{-S}$.
In particular $\delta\ge4^{-S}/8$ for every layout law.

To see the upper bounds, track the three output probabilities of each
input. A fair switch replaces two coordinates by their average.
This is the elementary averaging operation in symmetric gossip
\cite{SLJJ}. Compare also partial shuffles with arbitrary swap
probabilities \cite{JJL}. After subtracting the constant vector
$(1/3,1/3,1/3)$, a switch is orthogonal projection onto a line in the
zero-sum plane. The three lines are spanned by permutations of
$(1,1,-2)$. Squared norm stays unchanged for a repeated pair and is
multiplied by $1/4$ for a different pair. After the first switch the
sum of squared norms over all three inputs is one. Uniformly choosing
an input and output divides it by nine. Hence, with $c$ changes
between successive pairs, the conditional variance is $4^{-c}/9$.
Independent uniform pairs multiply its expectation by
$1/3+(2/3)/4=1/2$. With two fixed initial switches and $t$ additional
switches we obtain
\[
 \Var(P)=\frac{4^{-t}}{36}\quad\text{for alternating pairs},\qquad
 \Var(P)=\frac{2^{-t}}{36}\quad\text{for random pairs}.
\]
These estimates apply to the marginal law averaged over all layouts.
For one block they also give sharpness up to constants in both
bounds of Lemma~\ref{lem:quadratic}. The first switch makes
permutations equally likely within each pair with the same image of the
untouched input. If the row of that input is $u$, the other two rows
are $(\mathbf 1-u)/2$. Thus the permutation chi-square divergence is
$3\sum_j(u_j-1/3)^2$, twice the sum of squared norms of all three
centered rows. Consequently $\kappa=18\Var(P)$.

For the second bound consider the same independent uniform input
assignments, with the output wiring now chosen by \eqref{eq:reroute}.
By the same parallel-arc symmetries, $K_\infty(x,E)$ depends on $x$
only through $\ind_E(x)$. Indeed, the wiring likelihood depends only on
the local permutation, and the symmetry group is transitive on each
of the two permutation classes. Here $Z_i=3(1+P)/4$.
Averaging $w_i(x)$ over $\mu$ conditional on $E$ or $E^c$ gives
$2Z_i\nu_i(E)=3P$ or $2Z_i(1-\nu_i(E))=3(1-P)/2$. Thus, writing
$F=2P/(1+P)$ and using $\E_r P=1/3$, we get
\[
 K_\infty(x,E)=
 \begin{cases}
  \E_r[3P F]=1/2+3\delta & (x\in E),\\
  \E_r[3(1-P) F/2]=1/2-3\delta & (x\notin E).
 \end{cases}
\]
The row diameter is at least $6\delta\ge3\kappa/16$. In fact
$\ind_E-1/2$ is an eigenfunction with eigenvalue $6\delta$.
This calculation is for exact inner sampling with fresh shuffles
at both ends, including the input shuffle before setting the outputs.

Each block has one entrance and one exit. Closing them together gives
the original example. Since an internal cycle cannot leave its block,
the legal tours form a product, both before and after expansion.
Averaging independent layouts and assignments preserves the product.
The only discrepancy is therefore between $k$ independent coins with
success probability $1/2-\delta$ and $k$ fair coins. The distance is
at most $\min\{1,\sqrt{2k}\,\delta\}$ by Pinsker and the bound of
relative entropy by chi-square divergence for each coin.

For the lower bound use a majority of the largest odd number
$l=2r+1\le k$ of coins, interchanging success and failure. At parameter
$1/2+u$ the derivative of its success probability is
$l\binom{2r}r(1/4-u^2)^r$ by telescoping the binomial sum. For
$0\le u\le1/(4\sqrt l)$ this is at least a constant times $\sqrt l$.
Indeed $\binom{2r}r4^{-r}\ge1/(2\sqrt r)$ for $r\ge1$ by induction,
and $(1-4u^2)^r\ge1-4ru^2$. The case $r=0$ is immediate. Integration
to $\min\{\delta,1/(4\sqrt l)\}$ proves the required order.
For $k\delta^2\to\infty$ the distance tends to one, by testing the
empirical mean halfway between its two expectations.
\end{proof}

For sufficiently small $\eps$, the optimal switch budget on this family
is $\frac14\log_2 k+\frac12\log_2(1/\eps)+O(1)$ per block. The random
suffix doubles the leading terms. The assumption on port assignments
is essential. With just the two initial switches, a distinguished input
has row $(1/2,1/4,1/4)$ if routed to the first wire. Route the distinguished
output to a wire giving $P=1/2$ with probability $3/8$ and $P=1/4$
otherwise. Then $(3/8)(2/3)+(5/8)(2/5)=1/2$. Randomizing the remaining
two input and output ports independently gives an exactly uniform
projection on this graph. Here the rule uses the identities of neighboring
vertices to assign ports nonuniformly. Proposition~\ref{prop:seven}
requires independent uniform assignments.

\section{A direct proof for the reference walk}\label{sec:direct}

We prove the bound used in \eqref{eq:Anari} from the successor
permutation. Anari \cite[Theorems 6--8]{Anari26} proves a stronger
constant using a skew-symmetric matrix, a basis of excitations and
entropic uncertainty. We retain the idea of charging entropy to the
degree in an orthogonal expansion. The derivation below works with
real signed flips on two Boolean cubes. It uses no determinant
representation and bounds entropy by a sum of squared tails.
The two cubes are proof devices. Neither is stored by the sampler.

\subsection{A signed indicator of tours}

Identify a bit string with its set of ones. Write $x+i$ for flipping a
bit and $x+t$ for symmetric difference. On an ordered set of coordinates
let
\[
 s_i(x)=(-1)^{|\{j\in x:j<i\}|},\qquad
 r_i(x)=(-1)^{|\{j\in x:j>i\}|},\qquad p(x)=(-1)^{|x|}.
\]
For a fixed ordering of the $n$ vertices we construct a real function
$w$ on their cube satisfying $w^2=\ind_\Omega$ and
\begin{equation}\label{eq:match}
 \sum_{i\in t}s_i(t)w(x+i)w(x+t+i)=0
 \qquad\text{for all }x,t.
\end{equation}
These are the matchgate identities \cite[Eq.~(2.6)]{CG14}, up to
an overall sign. We give the construction to verify the support
and the signs in the tour convention.

Take a tour as the zero string. Translating all strings by a fixed
set preserves \eqref{eq:match}. Write $\sigma_x$ for the inverse of
the successor permutation at $x$. On the $2n$ arrivals, choose the
order along $\sigma_\emptyset$, starting just after a distinguished
arrival $e$ and ending at $e$. For functions on the arrival cube define
\[
 (L_a u)(y)=s_a(y)u(y+a),\qquad
 (R_a u)(y)=r_a(y)u(y+a).
\]
Each $L_a$ is a symmetric involution. Distinct $L_a,L_b$ anticommute,
since precisely one flip changes the other sign. Every $L_a$ commutes
with every $R_b$, since the two signs change together or neither changes.
At the two arrivals $a_i,b_i$ of vertex $i$ set
\[
 B_i=(L_{a_i}-L_{b_i})/\sqrt2,\qquad \tau_i=(a_i\,b_i).
\]
Expansion gives $B_i^2=I$, $B_iB_j=-B_jB_i$ for $i\ne j$ and
$B_iL_a=-L_{\tau_i(a)}B_i$ for every $a$. In particular the $B_i$
are orthogonal.

Start with $u_\emptyset(y)=(1+p(y))/2$. For $x=\{i_1<\cdots<i_k\}$
use $u_x=B_{i_1}\cdots B_{i_k}u_\emptyset$. Hence
$B_i u_x=s_i(x)u_{x+i}$. The following equations hold:
\begin{align}
 p(y)u_x(y)&=p(x)u_x(y),\qquad
   \|u_x\|_2^2=\|u_\emptyset\|_2^2=2^{2n-1},\label{eq:grading}\\
 R_a u_x&=\eta_a p(x)L_{\sigma_x(a)}u_x,\qquad
 \eta_e=1,\quad \eta_a=-1\ (a\ne e).\label{eq:rear}
\end{align}
Indeed, each $B_i$ reverses parity and preserves the counting norm.
For $x=\emptyset$ and $a\ne e$, the product
$r_a(y)s_{\sigma_\emptyset(a)}(y)$ is $p(y)$, which is $-1$
whenever $u_\emptyset(y+a)$ is nonzero. At $e$ both signs
are one. To propagate \eqref{eq:rear} use
$\sigma_{x+i}=\tau_i\circ\sigma_x$, commute $B_i$ through $R_a$
and apply the identity for $B_iL_{\sigma_x(a)}$.

Put $w(x)=u_x(\emptyset)$ and $v_x(a)=u_x(\{a\})$.
For all $x,a$,
\begin{equation}\label{eq:single}
 v_x(a)=-\eta_a v_x(\sigma_x(a)).
\end{equation}
For odd $x$ this is \eqref{eq:rear} at the origin. For even $x$
both sides vanish by \eqref{eq:grading}.

If $\sigma_x$ has one cycle, \eqref{eq:single} forces all singleton
values to vanish, since the product of its signs around the cycle
is $-1$. Squaring \eqref{eq:rear} shows that $u_x(y+a)^2$ is
independent of $a$ for each $y$. Thus two flips preserve the square,
so it vanishes on odd sets and is $w(x)^2$ on even sets.
The norm in \eqref{eq:grading} gives $w(x)^2=1$.

If $\sigma_x$ has several cycles, odd $x$ already give $w(x)=0$ by
parity. For even $x$, take a cycle $C$ avoiding $e$ and choose $b\in C$.
Sum \eqref{eq:rear} over $a\in C$ at $y=\{b\}$. Permuting the right
side within $C$ gives
\[
 0=\sum_{a\in C}(r_a(y)+s_a(y))u_x(y+a)=2w(x).
\]
This proves the support assertion.

Finally take $z=x+t$. Equation~\eqref{eq:single} gives
$\sum_a v_x(a)v_z(a)=\sum_a v_x(\sigma_x(a))v_z(\sigma_z(a))$.
In the second sum relabel by $\sigma_x(a)$.
The relative permutation swaps the two arrivals precisely at
vertices of $t$. Subtracting the sums gives
\[
 \sum_{i\in t}(v_x(a_i)-v_x(b_i))(v_z(a_i)-v_z(b_i))=0 .
\]
The first difference is $\sqrt2\,s_i(x)w(x+i)$ by evaluating
$B_i u_x$ at the origin. The other one has the same formula for $z$.
Since $s_i(x)s_i(z)=s_i(t)$, this proves \eqref{eq:match}.

\subsection{Orthogonality and the cost of a repair}

Let $Z=|\Omega|>0$. On the vertex cube set
\[
 \chi_t(x)=\prod_{j\in x}s_j(t),\qquad U_t(x)=\chi_t(x)w(x+t).
\]
The phase is multiplicative in each argument under symmetric difference.
In particular \eqref{eq:match} gives the local cancellation
\begin{equation}\label{eq:removed}
 \sum_{i\in t} w(y+i)U_t(y+i)=0 .
\end{equation}
For $t\ne\emptyset$, summing over all $y$ proves
$|t|\langle w,U_t\rangle=0$. Translating by $s$ shows
$\langle U_s,U_t\rangle=\chi_{s+t}(s)\langle w,U_{s+t}\rangle$.
The columns have squared norm $Z$ and form a basis.

Normalize $\E_\mu f^2=1$, and extend $g=wf$ by zero off $\Omega$.
Write $g=\sum_t c_t U_t$. Then $\sum_t c_t^2=1$ and
$c_\emptyset=\E_\mu f$. Define
$J_f=\sum_t |t|c_t^2$. We claim that
\begin{equation}\label{eq:degree-cost}
 J_f\le n\calE_P(f,f).
\end{equation}
For a possible intermediate string $y$ write
$d_y=\sum_i w(y+i)^2$. Group the squared differences in
\eqref{eq:base-lsi} by $y$. Every legal neighbor appears once as
the starting state and the second neighbor is uniform. Expanding
the conditional variance gives
\[
 nZ\calE_P(f,f)=n\sum_x g(x)^2
       -\sum_{y:d_y>0}\frac{(\sum_i w(y+i)g(y+i))^2}{d_y}.
\]
Inside the numerator replace $g(y+i)$ by
$b_i(y)=\sum_{t:i\notin t}c_tU_t(y+i)$. The removed terms sum to
zero by \eqref{eq:removed}. Cauchy--Schwarz bounds the quotient by
$\sum_i b_i(y)^2$. Summing over all $y$ and using orthogonality
bounds the subtracted sum by $Z\sum_t(n-|t|)c_t^2$.
This proves \eqref{eq:degree-cost}.

\subsection{Entropy from squared tails}

Let $V_k=\sum_{|t|>k}c_tU_t$ for $0\le k\le n$.
There are at most $(n+1)^k\le n^{2k}$ sets of size at most $k$,
by listing their elements and padding. As $|U_t|\le1$,
Cauchy--Schwarz gives $|g-V_k|\le n^k$ everywhere. Also
\[
 \sum_{k=0}^{n-1}\E_\mu V_k^2
 \le Z^{-1}\sum_{k=0}^{n-1}\sum_x V_k(x)^2=J_f,\qquad
 1-(\E_\mu f)^2\le J_f .
\]
The inequality in the first display term matters because $V_k$ can
be nonzero off $\Omega$.

Write $D(a)=a^2\log(a^2)-a^2+1$. On $\Omega$, $|g|=|f|$.
If $|f|\le2$, then $D(f)\le(f^2-1)^2\le9(|f|-1)^2$.
Otherwise take the least $r$ with $|f|\le2n^r$. We have $1\le r\le n$
since $V_n=0$. For every $k<r$ we have $|f|\le2|V_k|$, and
$\log(f^2)\le4r\log n$. Thus $D(f)\le16\log n\sum_{k<n}V_k^2$.
Finally
$\E_\mu(|f|-1)^2=2(1-\E_\mu|f|)\le2(1-(\E_\mu f)^2)$.
Averaging both bounds and applying \eqref{eq:degree-cost} yields
\[
 \Ent_\mu(f^2)=\E_\mu D(f)
 \le (18+16\log n)J_f
 \le 16n(\log n+2)\calE_P(f,f).
\]
Homogeneity gives the general inequality, including the zero function.

\section{Verification and provenance}\label{sec:checks}

\subsection{A second proof of the endpoint bound}

We give the version used by the finite-tree proof in Lean.
Average $f$ over any coordinates outside $A$. Keep the ordering in
Lemma~\ref{lem:endpoint}, and let $J_k$ be the increase in prefix
information $I_S$ upon revealing bit $k$. Write $s_k=1/r_k$ and
$c=1440$. In this order $\sum s_k\le4$, and the change in $w$ at
coordinate $k$ is at most $cs_k$.

At a node of the binary tree of prefixes, let $a_0,a_1$ be the two
child means of $f$, and let $w_0,w_1$ be those of $w$.
Write $a=(a_0+a_1)/2$. The entropy increase at that node is
\[
 G=\tfrac12(a_0\log a_0+a_1\log a_1)-a\log a .
\]
By the variance bound in \eqref{eq:row},
$G\ge(\sqrt{a_0}-\sqrt{a_1})^2/4$. Factoring $a_0-a_1$
gives $((a_0-a_1)/4)^2\le aG$. These inequalities include zero means.

The conditional covariance of $f,w$ is the average of the two child
covariances plus $(a_0-a_1)(w_0-w_1)/4$. The last term is at most
$cs_k\sqrt{aG}$ in absolute value, since the two subtrees can use
identical later bits. At this depth the means of $a$ and $G$ are
$m_f$ and $J_k$. Sum the recursion down to the leaves, where the
covariances vanish. Two applications of Cauchy--Schwarz give
\begin{align*}
 |\operatorname{Cov}(f,w)|
 &\le c\sqrt{m_f}\sum_k s_k\sqrt{J_k},\\
 \operatorname{Cov}(f,w)^2
 &\le 4c^2m_f\left(I_{ij}+I_R/d+I_A/N\right).
\end{align*}
Since $\E w=1$, the left side is $(\E(fw)-m_f)^2$, which dominates
$m_f(\sqrt{\E(fw)}-\sqrt{m_f})^2$. Use $4c^2\le 2b^2$ and treat
$m_f=0$ directly to obtain \eqref{eq:endpoint}.

\subsection{Why the induced law on wirings matters}

Consider two vertices $A,B$, with a loop numbered $0$ at $A$, arcs
$1,2$ from $A$ to $B$ and arcs $3,4$ returning. Use input order
$(0,3,4)$ and output order $(0,1,2)$ at $A$. Write its local
permutation as the three outputs in arrival order. The four possible
tours give $102,120,201,210$ in this order, each with a unique
transition at $B$. Put just two switches at $A$, on wire pairs
$(0,1),(1,2)$, using zero-based indices. In lexicographic order of
the six output wirings, the numbers of lifts of each tour are
\[
\begin{array}{c|rrrr|c}
 \rho &102&120&201&210&\text{total}\\\hline
 012&1&0&1&0&2\\
 021&1&0&1&0&2\\
 102&1&1&0&1&3\\
 120&1&1&0&1&3\\
 201&0&1&1&1&3\\
 210&0&1&1&1&3
\end{array}
\]
Each row tries the four settings $z$, counting $\rho\circ p(z)$
only when it is one of the displayed permutations.
Selecting a uniform row, then a uniform lift in that row, gives tour
probabilities $(5/18,2/9,5/18,2/9)$, at distance $1/18$ from uniform.
Under \eqref{eq:reroute} with uniform input, the row probabilities are
the row totals divided by $16$. A uniform draw within the selected
row then gives each lift probability $1/16$. Each column contains
four lifts, so the projected tour is again uniform.

\subsection{Scope of the checks}

The arXiv ancillary files include the Lean sources, Python scripts and
verification reports. We rebuilt the entry module \texttt{PulseIndex}
and its imports with Lean~4.37.1 and replayed them in a fresh kernel
environment. The project contains no \texttt{sorry} or custom axioms.
Its proofs depend only on \texttt{propext}, \texttt{Classical.choice}
and \texttt{Quot.sound}.

The theorem \texttt{BitRows.paper\_contraction} proves
Theorem~\ref{thm:comparison} with $C=2^{38}$, using the second
endpoint argument above. The development then iterates the walk
and projects to tours. The port model represents a
graph by a permutation matching outgoing to incoming ports, and
identifies the legal bit strings with one-cycle successor permutations.
The theorem \texttt{SignedTours.tour\_lsi} proves \eqref{eq:Anari}
by the argument in Appendix~\ref{sec:direct}. The theorem
\texttt{BitRows.degree\_two\_tours} bounds total variation for a fixed
starting tour, a fresh fair table and the stated step count, before
either cutoff. The alternative coverage argument is checked as a
local lemma.

For general degrees, \texttt{BitRows.directed\_tours} starts with
a permutation from outgoing to incoming ports after suppression
of degree-one vertices. It constructs the switch locations, the expanded
graph, the bijection \eqref{eq:bijection} and the round kernel.
The theorem uses a nonempty original tour space, at least two expanded
vertices, the stated degree and size bounds and an initial probability law. It proves error at most
$2^{-q-2}$ after $T$ ideal rounds with $hT\ge q+2$.
The shared-schedule collision calculation and the spectrum of the
lazy walk are proved inside the development. The spectral argument
sums over ordered pairs and therefore uses twice the Laplacian
in Appendix~\ref{sec:switches}.

The theorem \texttt{TourRuntime.Ticket.finite\_tours} starts
from the same port model with an initial legal tour. More precisely,
the number of degree-two vertices plus the sum of the larger degrees
must be at most $m$, and the expansion must have $n\ge2$ vertices.
It constructs finite trees of uniform requests for the switch pairs,
settings, tables, online tests and moves. It proves their ideal law,
applies the two global cutoffs and gives a fair-bit decision tree
with the resulting law. Its total variation error is at most $2^{-q}$.
For $j=4(B_*+q+2)$ it bounds the depth by $12hj$ and proves
\[
 (j+m)H_*^2\le 2^{94}mh^7(h+q),\qquad nL+m\le529mh^2 .
\]
Converting these estimates to RAM bounds requires accounting for
the work and storage needed to implement the record operations.
The finite trees describe probability laws. A run follows a single
branch of each tree it uses. The formalization includes the search for
a crossing on a forest walk with an arbitrary sequence of sides.

The theorem \texttt{RawEuler.Compact.near\_linear} starts from
the two endpoint arrays and a distinguished arc. It constructs a
legal initial tour and bounds the error of the returned successor
array. The theorem \texttt{RawEuler.Compact.dyadic} gives the
bound $2^{-q}$ directly. The finite-precision analysis includes
decoding $q$, generating bounded integers from fair bits and
bounding the effect of both cutoffs. Given a binary encoding
of $q$ of length at most $\lceil\log_2(2(q+2))\rceil$,
\texttt{RawEuler.Compact.resident\_law} identifies the returned
array and the final random-bit position on every tape. Under fair
bits, the two rooted tree projections of the sample each satisfy
the error bound. They need not be independent.
The theorem \texttt{RawEuler.Compact.resident} also bounds the
number of bits per word, which can grow with $q$.

The cost model charges operations on records. It includes the
replacement search after a forest edge is deleted and accounts for
prefixes stopped during a query. The separate degree-two result
\texttt{RawEuler.SinglePass.checked} takes an initial tour and a
bound on the cost coefficient of the supplied data structure.
Some refinements check addresses, word widths and storage reuse.

\head{From records to word operations}
The paper proof accounts for individual RAM instructions and
bounds the number of words simultaneously in use across the
entire algorithm. A proof of these two steps on a single
instruction-level machine remains outside the formalization.
The complexity bounds do not describe the time or memory used
by a Lean evaluator.

For Appendix~\ref{sec:sharp}, the formal bounds concern finite
observations of the schedule and the cost of refreshing bits.
The upper bound uses different inspection times and constants.
For Appendix~\ref{sec:conditioning}, the checks include the seven-arc
completion counts, the dyadic obstruction, the two suffix rules,
their product construction and a majority bound.

The Python checks use exact arithmetic for the examples and small
identities. To test witness selection and restoration, the reporting
test scans for replacement edges and stores ordered sequences as lists.
The time bound in Lemma~\ref{lem:report} relies on the dynamic
connectivity structure and balanced sequence trees.

\head{Provenance and AI assistance}
The author set the goal of near-linear tour sampling, directed the
research throughout, and initiated the Lean~4 formalization. Under the
author's supervision, OpenAI Codex was used to explore alternative
approaches, develop the sampler and its proofs, build the Lean~4
formalization, and draft and typeset the manuscript, with review and
cross-checking input from Google Gemini. The core mathematical claims
and finite-precision guarantees are machine-checked in Lean~4
(Appendix~\ref{sec:checks}).

\end{document}